\documentclass[twocolumn]{aastex701}
\usepackage{apjfonts}
\usepackage{subfigure}
\usepackage{multirow}
\usepackage{amsmath}
\usepackage{booktabs}
\usepackage{threeparttable}
\usepackage[shortlabels]{enumitem}

\begin{document}

\title{``I'm back'': The dramatic return(s) of soft X-ray flares years after an X-ray-peaks-before-optical tidal disruption event}

\correspondingauthor{Zheyu Lin, Ning Jiang, Dongyue Li}

\author[orcid=0000-0003-4959-1625,sname='Lin',gname='Zheyu']{Zheyu Lin}
\affiliation{Université Paris Cité, CNRS, Astroparticule et Cosmologie, F-75013 Paris, France}
\affiliation{Department of Astronomy, University of Science and Technology of China, Hefei 230026, China}
\affiliation{School of Astronomy and Space Sciences, University of Science and Technology of China, Hefei, 230026, China}
\email[show]{zheyu.lin@apc.in2p3.fr}

\author[0000-0002-7152-3621]{Ning Jiang}
\affiliation{Department of Astronomy, University of Science and Technology of China, Hefei 230026, China}
\affiliation{School of Astronomy and Space Sciences, University of Science and Technology of China, Hefei, 230026, China}
\email[show]{jnac@ustc.edu.cn}

\author[0000-0001-9608-009X]{Zhen Pan}
\affiliation{Tsung-Dao Lee Institute, Shanghai Jiao-Tong University, Shanghai, 520 Shengrong Road, 201210, China}
\affiliation{School of Physics \& Astronomy, Shanghai Jiao-Tong University, Shanghai, 800 Dongchuan Road, 200240, China}
\email{zhpan@sjtu.edu.cn}

\author[0000-0001-6350-8168]{Brenna Mockler}
\affiliation{The Observatories of the Carnegie Institution for Science, Pasadena, CA 91101, USA}
\affiliation{Department of Physics and Astronomy, University of California, Davis, CA 95616, USA}
\email{bmockler@carnegiescience.edu}

\author[0000-0003-4225-5442]{Yibo Wang}
\affiliation{Department of Astronomy, University of Science and Technology of China, Hefei 230026, China}
\affiliation{School of Astronomy and Space Sciences, University of Science and Technology of China, Hefei, 230026, China}
\email{wybustc@ustc.edu.cn}

\author[0000-0001-7689-6382]{Shifeng Huang}
\affiliation{Department of Astronomy, University of Science and Technology of China, Hefei 230026, China}
\affiliation{School of Astronomy and Space Sciences, University of Science and Technology of China, Hefei, 230026, China}
\email{sfhuang999@ustc.edu.cn}


\author[0000-0002-4562-7179]{Dongyue Li}
\affiliation{National Astronomical Observatories, Chinese Academy of Sciences, Beijing 100101, China}
\email[show]{dyli@nao.cas.cn}

\author[0000-0002-2006-1615]{Chichuan Jin}
\affiliation{National Astronomical Observatories, Chinese Academy of Sciences, Beijing 100101, China}
\affiliation{School of Astronomy and Space Sciences, University of Chinese Academy of Sciences, Beijing 100049, China}
\email{ccjin@nao.cas.cn}

\author[0000-0003-1702-4917]{Wenda Zhang}
\affiliation{National Astronomical Observatories, Chinese Academy of Sciences, Beijing 100101, China}
\email{wdzhang@nao.cas.cn}

\author[0000-0001-8319-6034]{Erlin Qiao}
\affiliation{National Astronomical Observatories, Chinese Academy of Sciences, Beijing 100101, China}
\affiliation{School of Astronomy and Space Sciences, University of Chinese Academy of Sciences, Beijing 100049, China}
\email{qiaoel@nao.cas.cn}

\author[0000-0002-0934-2686]{Sixiang Wen}
\affiliation{National Astronomical Observatories, Chinese Academy of Sciences, Beijing 100101, China}
\email{wensx@bao.ac.cn}

\author[0009-0009-8982-2361]{Mingjun Liu}
\affiliation{National Astronomical Observatories, Chinese Academy of Sciences, Beijing 100101, China}
\email{mjliu@bao.ac.cn}

\author[0000-0001-8266-3024]{Weimin Yuan}
\affiliation{National Astronomical Observatories, Chinese Academy of Sciences, Beijing 100101, China}
\affiliation{School of Astronomy and Space Sciences, University of Chinese Academy of Sciences, Beijing 100049, China}
\email{wmy@nao.cas.cn}

\author[0000-0003-0860-440X]{Alexis Coleiro}
\affiliation{Université Paris Cité, CNRS, Astroparticule et Cosmologie, F-75013 Paris, France}
\email{coleiro@apc.in2p3.fr}

\author[0000-0002-7660-2273]{Xu Kong}
\affiliation{Department of Astronomy, University of Science and Technology of China, Hefei 230026, China}
\affiliation{School of Astronomy and Space Sciences, University of Science and Technology of China, Hefei, 230026, China}
\affiliation{Frontiers Science Center for Planetary Exploration and Emerging Technologies, University of Science and Technology of China, Hefei, Anhui, 230026, China}
\email{xkong@ustc.edu.cn}

\begin{abstract}
The long-term X-ray variability of optically-selected tidal disruption events (TDEs) is still far from well understood. 
We report a second, comparably bright soft X-ray flare three years after the initial flare in AT~2022dsb, the only TDE known to have exhibited a bright soft X-ray flare before optical peak.  In 2022, an X-ray flare was serendipitously discovered by the fifth eROSITA all sky survey, and was almost immediately cut off as soon as the optical flare appeared. Its luminosity dropped by a factor of $\sim$39 ($\sim$437 after the Galactic absorption correction) in 19 days. From May to October 2025, a highly variable X-ray flare was re-discovered in the same position, but only a much weaker optical-UV component was found. Although there was one unambiguous eruption that lasted $<$4~hour, 2-hour-cadence X-ray monitoring observations excluded typical quasi-periodic eruptions. This new active period only lasted for $<$1~yr, as suggested by non-detections of Einstein Probe follow-up X-ray telescope (EP/FXT) during April and August 2026, corresponding to a decrease factor of $>$100. Archival data reveal another X-ray flare in mid-2023 between two flaring periods. Its dramatic late-time X-ray emission can be described by the second and third partial disruptions of a star over a period of $\sim$600 days. Nevertheless, repeated occultation of a warped outer disk or state transition caused by disk instability cannot be fully excluded. Multiwavelength monitoring observations in the next few years should continue to capture spectacular phenomena and unveil the exact driving factor of this event.
\end{abstract}



\section{Introduction} \label{sec:intro}
A tidal disruption event (TDE) occurs when a star passes too close to a black hole (BH) and its self-gravity is overcome by the tidal force of the BH. The star is tidally disrupted, and part of its debris is subsequently accreted by the BH, producing electromagnetic emission. Early works predict that a TDE should exhibit a transient flare whose luminosity rises in a few months and declines in a few months to years, and the spectral energy distribution (SED) should peak at soft X-ray to far-ultraviolet (FUV) bands \citep[e.g.,][]{Rees1988}. Following these predictions, TDEs were initially discovered in soft X-ray bands in the late 1990s \citep{Bade1996, Komossa1999}, and later in UV bands in 2006 \citep{Gezari2006}. \citet{Gezari2008,Gezari2009} dug out two more TDEs from the GALEX Deep Imaging Survey data. For the first time, optical and soft X-ray counterparts were detected. The co-existence of soft X-ray, UV and optical counterparts deeply influenced later TDE observational studies. In 2011, two TDEs were unraveled in the SDSS Stripe 82 data \citep{vanVelzen2011}, which were actually heralds of a large TDE population - Since 2012, the discovery rate of optical TDEs has entered an upward channel thanks to the involvement of several time-domain wide-field sky surveys, e.g., Pan-STARRS \citep[e.g.,][]{Gezari2012}, ASAS-SN \citep[e.g.,][]{Holoien2014}, ATLAS and (i)PTF/ZTF \citep[e.g.,][]{Arcavi2014, Blagorodnova2017, vanVelzen2021, Hammerstein2023, Yao2023}. In particular, ZTF has increased the discovery rate from $\sim$2 to $\sim$20 per year. The high cadence of these optical surveys allows for early identification and quick multiwavelength follow-up observations, which enable multiwavelength studies of TDEs. More recently, the Wide Field Survey Telescope (WFST) has begun extending the optical TDE sample to fainter apparent magnitudes and higher redshifts~\citep{Lin2022,Zhu2026,Wu2026}.

These studies reveal some similarities among these optically-selected TDEs as well as discrepancy with the early predictions. In particular, almost all optically-selected TDEs have UV counterparts, and the optical and UV counterparts evolve nearly simultaneously. Optically-selected TDEs have steep, ``blue" ($f_{\lambda}\propto\lambda^{-\alpha}, \alpha\sim2-3$) optical-UV SEDs that extend to $\sim1000-2000$ \AA, and most of them are faint in X-ray bands, which supports that the peaks of their SEDs may locate in the far-UV band \citep[e.g.,][]{Lin2025, Zhu2025, Hammerstein2026}. Among the remaining X-ray-bright TDEs, several variability modes have been found \citep[e.g.,][]{Saxton2020,Guolo2024}. These include an X-ray flare that lags months behind the optical-UV flare, a flare that follows the power-law-like decay of optical-UV flare, and more rarer modes such as flaring in early phases (e.g., AT~2019ehz, \citealt{Guolo2024}; AT~2020ocn, \citealt{Pasham2024}), quasi-periodic eruptions (QPEs) years after the optical-UV outburst (e.g., AT~2019qiz, \citealt{Nicholl2024}), and a unique case in which an X-ray flare preceded the typical optical-UV tidal disruption flare \citep[AT~2022dsb,][]{Malyali2024}.

In this paper, we report the return of prominent X-ray emission three years after the TDE AT~2022dsb (also known as eRASSt J154221.6-224012).
\citet{Malyali2024} analyzed its early X-ray and optical/UV evolution and classified it as a TDE. It is still the only confirmed TDE that showed an X-ray flare before the optical-UV flare. Hence, we have been carefully monitoring its multiwavelength evolution. In May 2025, we were intrigued by the possible rebrightening in optical bands, and applied for Swift target-of-opportunity (ToO) observations. Unexpectedly, a ``blinking" pattern was unraveled by XRT, making it a promising QPE candidate. However, the higher-cadence follow-up observations disfavored the QPE scenario. Instead, the archival data reveal a flare in between the two flaring periods, which may more naturally explained by repeated accretion.

The paper is organized as follows. In Section \ref{sec:reduce}, the procedures of observations and the data reduction are introduced. In Section \ref{sec:analyze}, we analyze the host galaxy and review the whole evolution of X-ray \& optical-UV flares. In Section \ref{sec:discuss}, we discuss the possible formation mechanisms for the observed flares. We reach a final conclusion in Section \ref{sec:conclusion}. All errors marked by ``$\pm$'' represent the 1$\sigma$ confidence intervals. We adopt a flat cosmology with $H_{0} =70$~km~s$^{-1}$~Mpc$^{-1}$ and $\Omega_{\Lambda} = 0.7$. Based on the spectra of the host galaxy, we adopt the redshift $z=0.0234$ for AT 2022dsb. We use the extinction law of \citet{Fitzpatrick1999}
with $R_V=A_V/ E(B-V)=3.1$ \citep{Osterbrock2006} and adopt a Galactic extinction of $E(B-V) = 0.213$ mag \citep{Planck2016}. All magnitudes are in the AB \citep{Oke1974} system.

\section{Data Analysis} \label{sec:analyze}
\subsection{Black Hole Mass of the Host Galaxy} \label{subsec:host}
The central black hole mass of the host galaxy can be derived from the velocity dispersion of the stellar continuum. As the Magellan/MagE spectrum we obtained on June 4, 2025 does not show broad emission lines, it can be roughly regarded as the host galaxy spectrum. We fit this spectrum by the penalized pixel-fitting (\texttt{pPXF}) software \citep{Cappellari2023}. 
We adopt the X-shooter Spectral Library (XSL) templates \citep{Verro2022}. The fitting result is displayed in Figure \ref{fig:ppxf}. The velocity dispersion derived from the stellar continuum is $\sigma=84.52\pm3.80$ km~s$^{-1}$. Using the relation of \citet{Kormendy2013}, we derive a black hole mass of log $(M_{\rm BH}/M_\odot)=6.85^{+0.32}_{-0.33}$. This is in agreement with that \citet{Malyali2024} derived from the stellar mass of the host galaxy ($M_\star$) using {\tt prospector}: log $(M_{\rm BH}/M_\odot)=7.3^{+0.2}_{-0.3}$ and the {\tt MOSFiT} fitting: log $(M_{\rm BH}/M_\odot)=6.4^{+0.2}_{-0.2}\pm0.2$ (system error), and the stellar mass we derive from $M_\star$ using {\tt CIGALE}: log $(M_{\rm BH}/M_\odot)=6.60\pm0.28$.

\subsection{Comprehensive view of X-ray \& optical variability}
\begin{figure*}[htb!]
    \centering
    \includegraphics[width=0.76\textwidth]{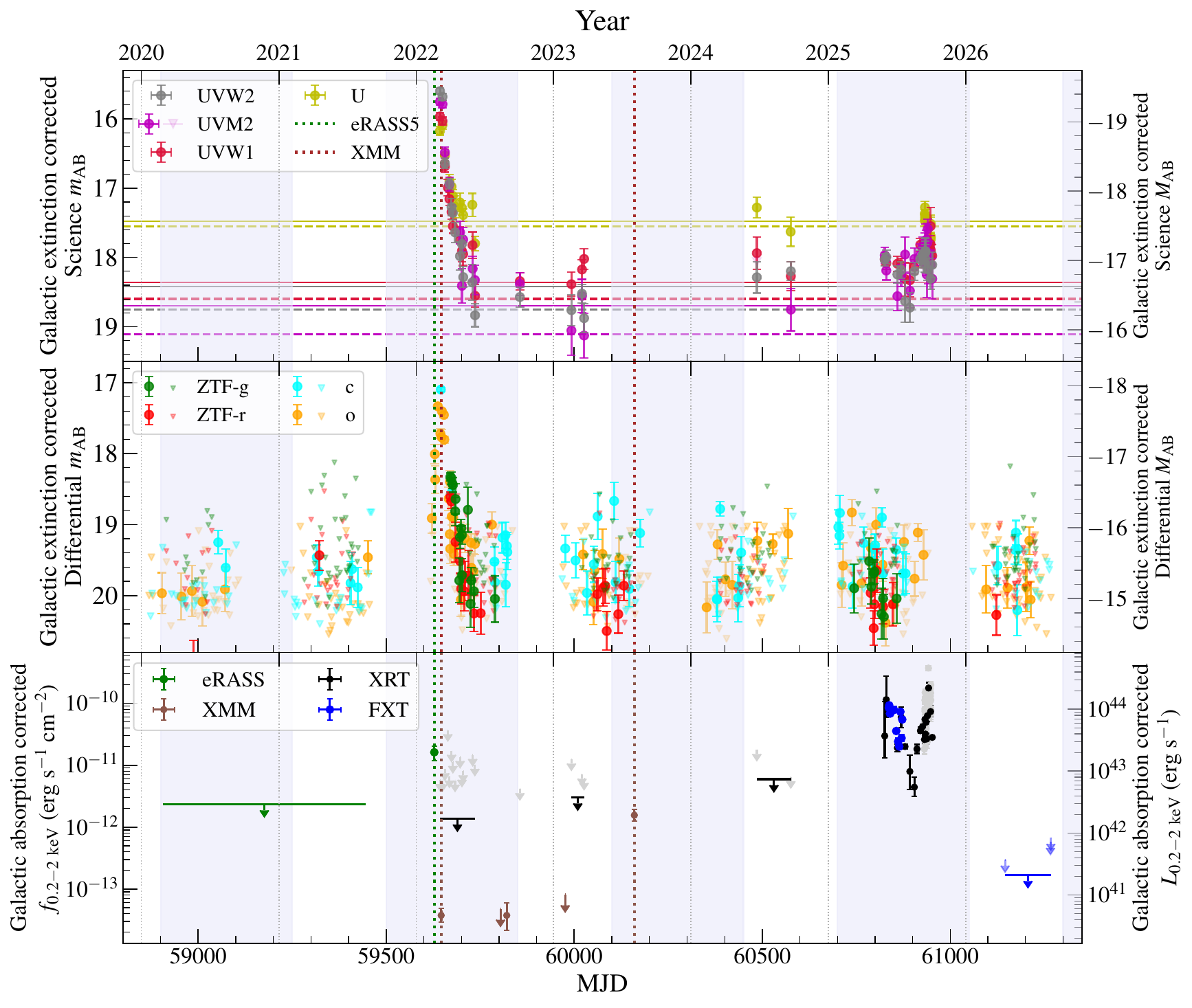}\\
    \includegraphics[width=0.38\textwidth]{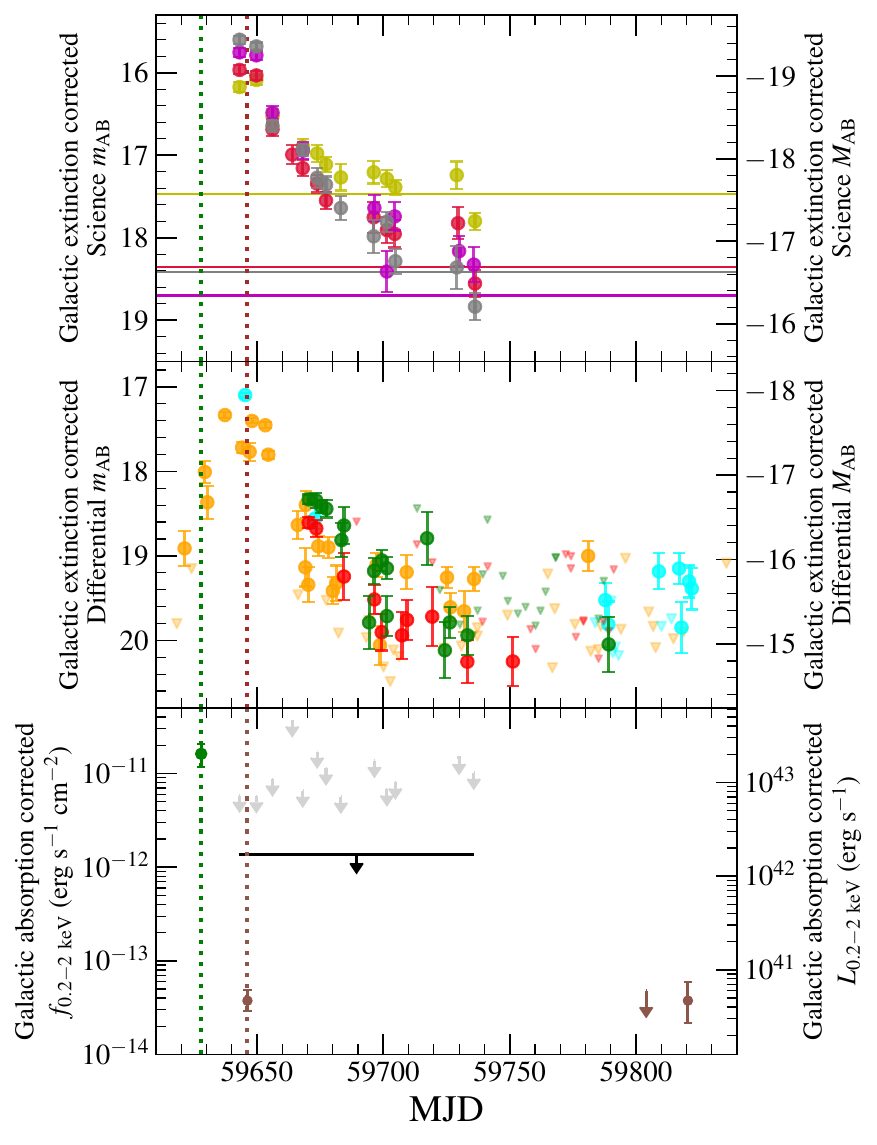}
    \hspace{0.6cm}
    \includegraphics[width=0.38\textwidth]{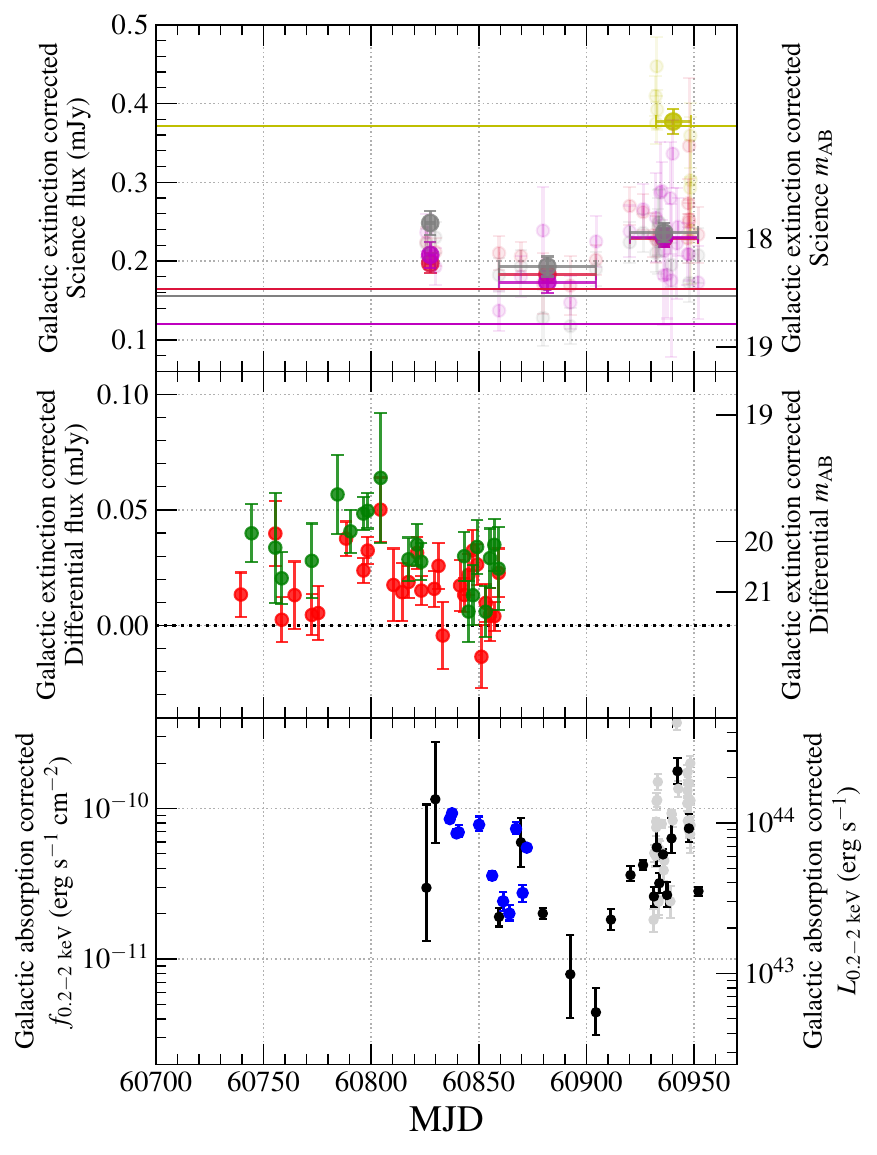}
    \caption{The Galactic-extinction-corrected science and differential optical-UV light curves and Galactic-absorption-corrected 0.2-2~keV flux curves of AT~2022dsb. For non-detections, 3$\sigma$ upper limits are plotted in down arrows. The dates of eRASS5 and XMM-Newton detections are shown in green and brown dotted vertical lines, respectively. Horizontal solid and dashed lines represent the UVOT fluxes on stacked images of MJD 59800--60600 (possible plateau period) and minimum host-galaxy contribution, respectively (See Section \ref{subsec:plateau} for details). \textbf{Top panel:} The full timeline. Light purple shades roughly mark the possible repeated TDE periods. \textbf{Bottom left panel:} The magnified timeline for the first X-ray and optical flare. \textbf{Bottom right panel:} The magnified timeline for the third X-ray flaring period. In the top panel, images from neighboring observations in each UV band are stacked and yield more precise photometric measurement. A UV counterpart is tentatively detected.}
    \label{fig:lc}
\end{figure*}

\begin{figure*}[htb!]
    \centering
    \includegraphics[width=0.3\textwidth]{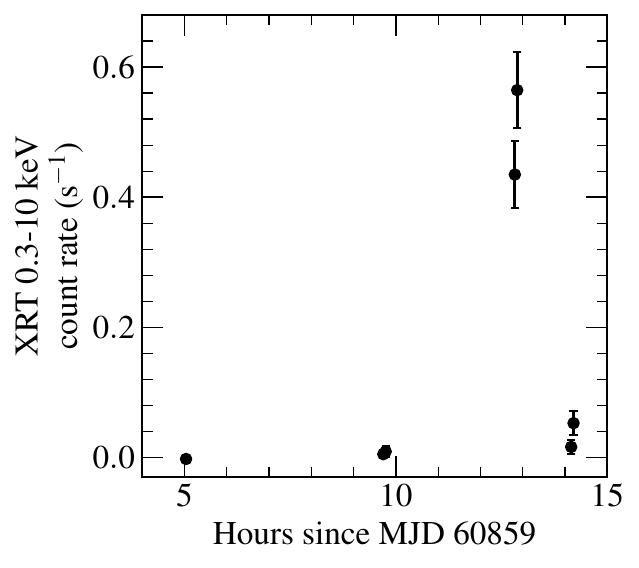}
    \hspace{0.3cm}
    \includegraphics[width=0.63\textwidth]{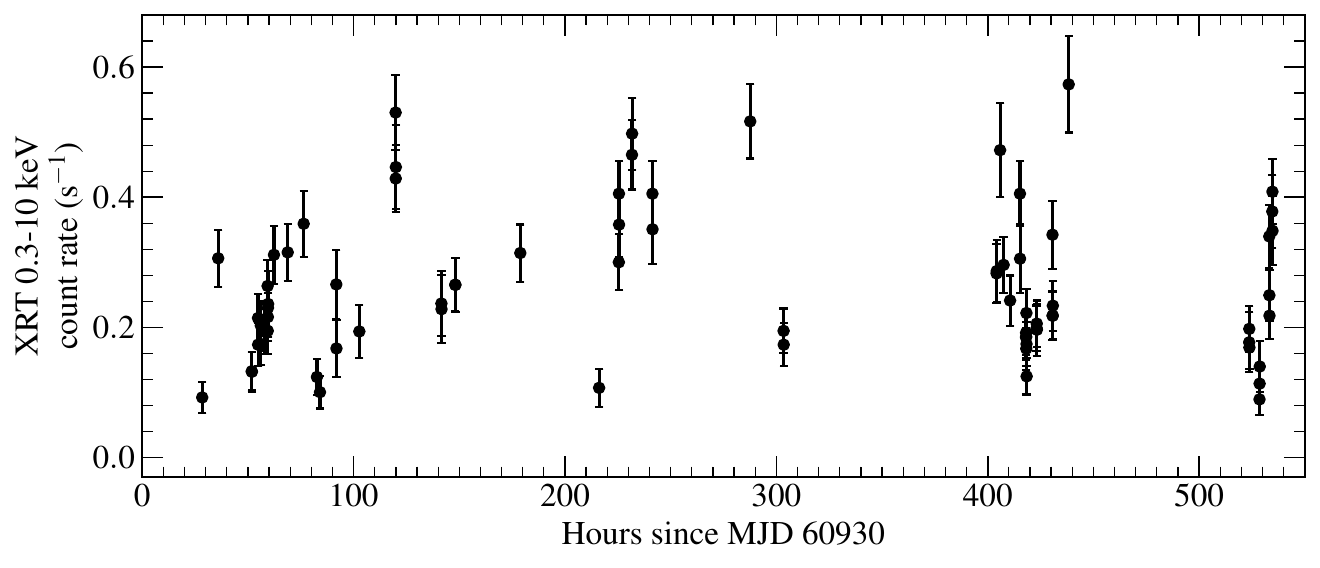}\\ 
    \caption{\textbf{Left panel:} The XRT 0.3-10~keV count curve in 200~s time bins for the XRT observation on MJD 60859, which clearly shows an eruption that lasts for $<$4~hr.  \textbf{Right panel:} An example for 200~s binned XRT 0.3-10~keV count rate curve on a $\sim$20-day timescale. To secure reliable count rates, only bins with $>$100~s exposures are accepted. After review, the flare on MJD 60859 is the only eruption in the whole X-ray light curve.}
    \label{fig:lc+}
\end{figure*}

In this section, we provide a comprehensive review of the X-ray \& optical variability since the onset of this event. In order to properly convert the count rates of different X-ray instruments to comparable luminosity, we perform X-ray spectral fitting, and the procedures are introduced in Section~\ref{subsec:xrayspec}. In the following paragraphs, we compare the X-ray luminosity and optical-UV magnitudes or fluxes during different stages of this event. For a clear display, we plot the X-ray and optical-UV light curves in Figure~\ref{fig:lc} and \ref{fig:lc+}.

\subsubsection{In 2022: Transient X-ray flare sharply turned off during the emergence of a prominent optical flare}\label{sec:2022}
The evolution of the first X-ray and optical-UV flares was reported and discussed in detail by \citet{Malyali2024}. We hereby briefly review them.

AT~2022dsb could have been an ``optically bright, X-ray quiet" TDE, without early-time eROSITA detection. The eROSITA all-sky survey (eRASS) visited this region every half year for five times. First four visits did not detect any source and provided tight limits on pre-flare luminosity and X-ray flare occurrence time. The fifth visit unveiled a prominent soft X-ray flare before the rise of the optical-UV flare, whose spectrum can be described by a blackbody of $kT\sim47$~eV. During the quick rise of optical-UV luminosity, the 0.2--2.0~keV luminosity dropped by a factor of $\sim$39, or $\sim$437 after the Galactic absorption correction, in only 19 days. Its TDE type was confirmed by two facts. First, it exhibited a transient broad H$\alpha$ emission line and He \textsc{ii} complex (which are not displayed in the spectrum taken during the optical-faint stage, as shown in Figure~\ref{fig:ppxf}). Second, the optical-UV spectral energy distribution (SED) is consistent with a blackbody of $(2-3)\times10^4$~K.

\subsubsection{From 2022 to 2024: A quiet long rise of the X-ray luminosity?}

To study what was undergoing between the first  X-ray outburst and the second one (will be introduced in Section~\ref{sec:2025}), we collect all X-ray data between 2022 and 2024, including five XMM-Newton epochs during MJD 59646 and 60159 (March 8, 2022 - August 3, 2023), and 19 XRT epochs during MJD 59643 and 60576 (March 5, 2022 - September 23, 2024). Although all XRT epochs failed to detect an X-ray source, three of the five XMM-Newton epochs detected the source. The first four epochs (MJD 59646 to 59976) indicate that the 0.2--2.0~keV X-ray luminosity was at a low level since the drop. The unabsorbed 0.2--2.0~keV luminosity for the first epoch is $\sim$437 times lower than that of the eRASS5 detection, while the later three epochs may dropped more since they only yielded non-detections.
While in the last epoch on MJD 60159, the unabsorbed 0.2--2.0~keV luminosity became $\sim$40 times brighter, although still $\sim$10 times fainter than the eRASS5 detected flare. 
After this, stacking two XRT non-detections on MJD 60485 and 60575 can constrain the unabsorbed 0.2--2.0~keV luminosity to $\lesssim$1.7 times that of the last XMM-Newton epoch, and therefore tightly constrain the X-ray emission level between MJD~60159 and 60576. However, a flare above this level was detected on MJD~60825, and in all observations after this, the intensity has been either equal to or higher than this level, at least until the last XRT observation on MJD 60952 before it moved out of the visible window. More details will be introduced in Section~\ref{sec:2025}.

In the optical-UV bands, the flare had been too faint to be detected by any optical or UV instrument (ZTF/ATLAS/UVOT) from MJD $\sim$ 59800 to $\sim$ 60700, until a much weaker flare was detected by ZTF.

\subsubsection{In 2025: Non-quasi-periodic X-ray eruptions occurred, extremely weak optical-UV flare}\label{sec:2025}

In May 2025, we were intrigued by a possible weak flare in the ZTF light curves, which might imply the start of a new optical flare like those found in repeated optical-UV TDEs (e.g., AT~2020vdq, \citealt{Somalwar2025}; AT~2022dbl, \citealt{Lin2024}; AT~2023uqm, \citealt{Wang2026}), and applied for Swift ToO observations. The observations unveiled an X-ray flare that had never been detected by XRT, since the first XRT observation was performed after the sudden drop of the first X-ray flare and the X-ray luminosity had not been bright enough to reach the flux limit of XRT. To our surprise, only $\sim$5 days later (MJD 60825.0 $-$ 60829.7), the flare got $\sim$10 times brighter and the luminosity was comparable with that of the first flare detected by eRASS5. Later observations revealed the quick drop and rise of the X-ray luminosity. 

These phenomena implied intense short-term X-ray variability and made this source a promising QPE-after-TDE candidate. Thus, we requested more ToO observations on both Swift/XRT and follow-up X-ray telescope (FXT) of Einstein Probe \citep[EP,][]{Yuan2015,Yuan2022,Yuan2025}. The XRT observation on MJD 60859 was unintentionally broken into three parts but coincidentally captured a short flare that lasted only $<$4~hr (left panel of Figure~\ref{fig:lc+}). Inspired by this, we were more convinced that this source could be undergoing QPEs, and applied for daily cadence monitoring. To our surprise again, all observations yielded detections well above the previous non-detection flux level. Later, two sets of multiple 500~s observations were performed. The cadence for the former set is $\sim$6~hr. While for the latter set, it is $\sim$2~hr. All observations resulted in detections despite intense variability, which were strongly against the typical QPE mode. For comparison, there was no significant variability comparable to that of the $<$4~h flare on MJD 60859 in either the eRASS5 or the last XMM-Newton epoch. In particular, Figure~5 of \citet{Malyali2024} shows persistent flux in the 7 visits during the $\sim$25~h duration of eRASS5. 

In addition, through our X-ray spectral fitting, we discover that the XRT and FXT spectra included intense spectral variability that can be characterized by a frequently viewed thermal component with $kT_{\rm BB}\sim100$~eV and an intermittently appearing non-thermal component with $\Gamma\sim3$. In particular, the spectrum for the flare on MJD 60859 can be better described by a single non-thermal component with $\Gamma\sim3$ than a single thermal component, and no additional component is needed.

While in the optical and UV bands, the possible recurrent flare turned out to be an extremely weak one. Its peak luminosity was over one order of magnitude (i.e., $\sim$3 mag) lower than that of the previous flare. A UV counterpart is only tentatively detected in UVOT observations.
Taking all these facts into consideration, we conclude that that a new kind of late-time TDE emission unambiguously exists in this event.

\subsubsection{In 2026: The prominent X-ray flare no longer exists}
In 2026, EP/FXT performed three observations during April to August. Surprisingly, the X-ray flux had already fallen below the detection limit of FXT, corresponding to a decrease factor of $>$100. Thus, the accretion process probably collapsed at a time between October 2025 and April 2026. Regarding that this source has repeatedly brightened, monitoring observations will still be performed in the next months to years.


In summary, AT~2022dsb shows evidence for a long-term increase in X-ray luminosity since the drop in 2022, and clearly displays unique late-time X-ray and optical variability that did not follow that found in any TDEs or QPEs. Its long-term increase if the X-ray luminosity reached a peak in 2025 that was comparable with that detected by eRASS5 in 2022, but its optical counterpart in 2025 was much fainter than that observed in 2022. At a time between October 2025 and April 2026, the accretion process probably ended, which caused a significant drop in X-ray luminosity and non-detections of FXT in 2026.

\section{Discussion}\label{sec:discuss}

In this section, we discuss which scenarios can be excluded by the observational facts and which pictures may be able to explain these facts.

\subsection{A nascent accretion disk created by a TDE}\label{subsec:TDEdisk}

In \citet{Malyali2024}, the authors explored the possible reasons using early-time X-ray and optical characteristics (Section \ref{sec:2022}), and found strong evidence for an early-time outflow: transient radio emission and absorption lines in the UV spectrum. The early X-ray emission might come from the nascent accretion disk emission, and as the fallback rate increased over time, the density of gas and optical depth along our line-of-sight rapidly increased and created the sudden drop in X-ray emission and rise in optical-UV emission. 

Following this assumed scenario, it is reasonable to ascribe the brightening in the last XMM-Newton epoch to the decrease in the optical depth, which means that the X-ray component was obscured 
during this period. The decrease of radio flux during the first and last XMM-Newton epoch suggests that the outflow might weaken during this period, and can tentatively support this scenario. However, although
the X-ray flux decreased as soon as the optical flux increased, it did not increase until $\sim$1 yr after when the optical flux declined, i.e., during MJD $\sim$ 59800 $-$ 60100, there was no X-ray or optical-UV emission exceeding $\sim$$10^{41}$~erg~s$^{-1}$. This puts tight constraints on the wavelength range of the reprocessed emission, and leaves two possible physical processes in this ``dark period'': the turn-off of the X-ray component or an obscuring component different from an outflow on the line of sight.

We therefore propose and discuss three likely scenarios that produced these X-ray and optical flares: 
\begin{enumerate}[nosep]
    \item Driven by a repeated partial TDE (rpTDE). The X-ray component might first be obscured by the outflow, then the accreting material was exhausted, halting the accretion. Later, the return of bound debris or accreting star reactivated the accretion disk and produced two short X-ray bright periods. 
    \item Driven by disk instability. The accretion disk created by a TDE experiences a transition from the super-Eddington to sub-Eddington phase. Due to the thermal-viscous instability, in a critical point a sharp drop in the accretion rate occurs and leads to a relatively dark period. As the debris falls back and accumulates on the disk, the accretion disk may switch back to the high state, but return to the low state rapidly following the exhaustion of materials. As a result, the accretion disk goes back and forth between the high and low accretion states.
    \item Driven by the obscuration of warped outer disk over the inner disk. The accretion disk persistently existed, but due to the misalignment of the disk and black hole spin, a warped outer disk was produced, which might have a much lower temperature than the inner disk. When it covered the inner disk on the line of sight, the X-ray emission was obscured \citep{Mummery2026}. Since this model has been recently raised and applied on this source, we will first discuss the robustness of this model based on our additional findings in the next subsection.
\end{enumerate}

The key difference between the rpTDE and disk-related scenarios is whether the debris fallback rate was boosted. If driven by a rpTDE, the fallback rate should be boosted in each return of the donating star. If the orbit of the donating star is stable, the boost in the fallback rate will be periodic. For disk instability or alignment of a warped disk, the fallback rate will not be boosted after the initial TDE. The disk-instability scenario mainly attributes the variability to the transition between high and low accretion rates, but the warped-disk scenario mainly attributes it to the obscuration of the warped outer disk. We discuss them one by one as follows.


\subsection{Driving factor of two late-time X-ray flaring states}

\subsubsection{Obscuration by the warped outer disk?}
As discussed in Section~\ref{subsec:TDEdisk}, the first X-ray and optical-UV flares indicate the formation of a nascent accretion disk. The disk might have been persistent since then, producing the X-ray flares at later phases. The warped outer disk can cover the inner disk, blocking its X-ray emission and reprocessing them into longer wavelengths like optical and UV bands. In \citet{Mummery2026}, ``delayed X-ray flares'' have been predicted as one of the observational signatures of the occultation, and the authors proposed 
AT~2022dsb as a salient example of this flare. In addition, the authors stressed that the intense variability among XRT observations in 2025 and the UV plateau from 2021 to 2025 strongly favored the existence of an accretion disk.

Compared to this article, our article provides a panoramic and most up-to-date view of this very special event. In detail, we find these additional observational facts that either support or disfavor this model: 
\begin{enumerate}[nosep]
    \item The X-ray brightening in the last XMM-Newton epoch in mid-2023. Its luminosity is $\sim$40 times brighter than the previous observation $\sim$340 days ago, and a few to a few tens of times fainter than those of all XRT and FXT observations which were $\sim$660--792 days after. This feature significantly shortened the duration of the possible delay. 
    \item The recent faint state revealed by FXT. The luminosity upper limits for these observations are a few tens to a few hundreds times lower than the luminosity of the XRT and FXT observations which were $\gtrsim$94--226 days before. Given the above facts (1 and 2), either repeated accretion or a gradual increase in luminosity on $\sim$2~yr timescale followed by a rapid drop in at least $\sim$3 months is needed to explain the evolution. Among TDEs, the latter evolution is only seen in AT~2021ehb \citep{Yao2022}, with a much shorter slow increase and rapid drop stages ($\sim$200~d vs. $\sim$10~d). Therefore, while a continuous evolution is still possible, repeated accretion or occultation
    can more easily explain the observed variability.
    \item The XRT and FXT spectra can be fitted by a frequently viewed thermal component with $kT_{\rm BB}\sim100$~eV and an intermittently appearing non-thermal component with $\Gamma\sim3$. The $<$4~h flare on MJD 60859 is best described by a single non-thermal component with $\Gamma\sim3$. The changes of spectra on daily timescale slightly favor a two-component and partially obscured disk model and the $<$4~h X-ray flare is in accordance with the prediction for localized inner disk temperature perturbation. This fact supports the two-disk model. 
    \item The host galaxy UV contribution is well estimated (Section~\ref{subsec:hostuv}) in this work. After subtracting the host contribution, no significant UV plateau is remained (Section \ref{subsec:plateau}). This disproves the existence of a bright UV plateau, which was one of the evidences for the existence of an accretion disk in \citet{Mummery2026}. The UV emission during the ``plateau'' state may instead be dominated by the original host-galaxy emission.
    \item A very faint optical counterpart before the third X-ray flare unveiled by ZTF and a possible UV counterpart tentatively detected by UVOT. Although the ZTF and UVOT light curve can only shallowly constrain whether the counterpart existed throughout the third X-ray flare, the ATLAS light curve can constrain the maximum flux during that and disapprove an optical-UV flare similar to the first one. The relatively weak optical response throughout the second and third flaring periods does not support reprocessed emission from a cooler outer disk.
\end{enumerate}
\smallskip

In summary, an inner-outer disk model can efficiently explain the observed X-ray variability, and repeated occultation of the outer disk is probably needed. However, the ``reprocessed'' emission in optical and UV bands is much weaker than predicted, representing a major weakness of this model.

\subsubsection{Repeated partial TDE?}\label{subsec:rpTDE}
We hereby discuss whether a rpTDE can power all these observed flares. If the two later flaring states were caused by the accretion of the materials in the second and third returns, we expect that there should be a period for each turn-on and-off cycle. Using the current X-ray light curve, we can constrain the flaring period to $\sim$300--350~d and the interval to $\sim$200--250~d (roughly marked in the top panel of Fig.~\ref{fig:lc}). If each flare is driven by each return of the same unlucky star, its orbital period should be $\sim$600~d, which is consistent with the periods of the reported candidate rpTDEs. Non-detections in the first four eRASS visits can constrain the onset of possible repeated partial TDEs. 


The optical-UV flare after the first X-ray flare is a few ten times brighter than those during two subsequent X-ray flares. Since the outflow might play an important role in the production of this optical-UV flare, the lack of outflows or a slight difference of the outflow ejecting cone that coincidentally move the viewing angle from in to out of this cone in the second and third partial TDE may be able to create the observed features. 

For the former case, the luminosity for the third X-ray flare is comparable to or even higher than that of the first flare. If the accretion rate is proportional to the luminosity given the same energy conversion factor, the accretion rate of the third X-ray flare should not be lower than that of the first X-ray flare. Under this accretion rate, an outflow should be able to create \citep{Goodwin2026}. Therefore, the lack of outflows should be less favored. However, the reprocessing model allows much higher accretion rate during the outflow phase, so it is still possible that the accretion rate in the third X-ray flare is lower than the peak accretion rate during the first optical flare, and is only able to create much weaker outflows.

For the latter case, it must explain the intense variability and the quick rise and drop of luminosity in each flaring period. 
Given that no significant reprocessed optical-UV emission was existing on the line of sight, the accretion rate needs to be stochastically evolved to account for the intense variability of the X-ray luminosity in the third flare. The high peak luminosity of $\sim$$10^{44}$~erg~s$^{-1}$ requires some accretion activity. The rise can be easily explained by the new injection of stellar debris, while the drop can only be explained by the exhaustion of the accreting materials. The previous case eRASS~J0456--20 exhibited similar phenomena, 
in which repeated X-ray flares occurred with $\sim$200-day intervals and no prominent UV counterparts were detected. The event was interpreted as a rpTDE \citep{Liu2023,Liu2024}.


To explain the observed X-ray flux and spectral variability in the third flaring period, an alternative disk-corona model that contains a rapidly evolving corona is probably needed. In previous X-ray TDEs such coronae have been observed \citep[e.g.,][]{Chakraborty2026}, and the spectral transition of AT~2022dsb between MJD 60856 to 60869 represents one of the quickest switches of inactive--active--inactive states observed in the TDE corona (Fig. \ref{fig:allspec}). 

In summary, rpTDE has a natural advantage in explaining the X-ray light curve, and a fast-evolving corona can account for the X-ray spectral and flux variability. The lack of strong optical counterparts in the later flares can be explained by either the lower accretion rate which only allows much weaker outflows, or the difference in the outflow cone between the first and the other flaring periods.

\subsubsection{Disk instability?}
We hereby discuss whether disk instability can create all these observed flares. The thermal-viscous instability of an $\alpha$-disk created by a TDE can undergo transition between high and low accretion rate through the so-called S-shaped curve \citep{Abramowicz1988}, and various works have explored its application and observational properties \citep[e.g.,][]{Shen2014,Lu2022,Piro2025,Guo2026,Guo2026b}. 

In this picture, we propose a heuristic scenario for this event: the accretion disk was created by the earliest fallback debris and immediately entered a super-Eddington phase, producing the first X-ray flare. Then the outflow and disk wind reprocessed the X-ray photons to the optical-UV bands, creating an optical-UV flare. They either blew out the surrounding material or continued obscuring the disk as the accretion rate declined, leading to a subsequent relatively dark period. The second X-ray flare could be created by either the dissipation of the obscuring outflow or the accumulation of the slower debris. The third flare might represent the return to the high accretion rate due to the accumulation of debris. Finally, disk instability was triggered, and the accretion rate dropped sharply to the current low state. 

However, on the technical side, current simulation works either require a declining long-term trend of bolometric luminosity \cite[e.g.][]{Shen2014,Guo2026b} or, even if not required, only allow short spikes on a timescale of a few days to create luminosity comparable to the early phase at late times \cite[e.g.][]{Shen2014,Lu2022,Piro2025,Guo2026b}. However, the third X-ray flare remained comparably bright to the first flare and much brighter than the second flare for at least $\sim$150 days, and in particular, the ``dark period'' between the first optical flare and the second X-ray flare disfavors the obscuration of a comparably bright X-ray component. Therefore, we find that current disk instability models are difficult to explain all the X-ray and optical-UV flares in this event. In summary, disk instability remains a possible solution to this event, but the observed phenomena pose a direct challenge to all current models, and demand for updates. Reliable predictions could only be made after the model could reproduce the event. 

\subsection{Implication on the X-ray and optical emission of TDEs}
By now, AT~2022dsb represents the only reported TDE in which the X-ray emission precedes optical emission. There exists a long debate on whether optical emission is produced by the reprocessed X-ray to extreme-UV emission (reprocessing model) or self-intersection of the debris stream (stream-collision model). In the reprocessing model, the disk can be quickly created and produce the early X-ray flare as well as the outflows for reprocessing, but the mechanism for rapid circularization does not reach a consensus \citep[e.g.,][]{Loeb1997,Strubbe2009}.
While in the stream-stream collision model, the accretion disk takes a longer time to create and only creates the X-ray emission after the optical emission \citep[e.g.,][]{Piran2015,Gezari2017}. 

In the AT~2022dsb case, the reprocessing model can reproduce most of the observed light curves \citep[e.g.,][]{Mockler2026} but does not explain the mechanism for rapid circularization, while the stream-stream collision model faces a strong challenge due to the prominent X-ray emission before the rise of optical emission. A possible unification for both scenarios was proposed by \citet{Steinberg2024}: the shocks produced by the stream-stream collision near the pericenter produce an early X-ray flare of $L_{\rm X}\sim\,$10$^{43}$~erg~s$^{-1}$ and the stream-disk interaction leads to rapid circularization of the disk and a stronger outflow that reprocesses most X-ray emission to optical/UV bands. We find the first X-ray and optical-UV flares to be perfectly suitable to this picture. In the later flaring period, the same process can be repeated after the new injection of stellar debris to produce the two later X-ray flaring periods. The two possible reasons for the lack of strong optical counterparts (Section~\ref{subsec:rpTDE}) are suitable for this scenario. Despite its self-consistency and convincing solving ability for this event, its exclusiveness among TDE models and universality among TDEs are still under debate. Conservatively speaking, the X-ray emission in this event confirms that at least some TDEs rapidly create X-ray emission by
either shocks at the radius of the forming disk or disk emission itself, as opposed to the traditional shock powered scenario where shocks occur at much larger radii and lower energies.






\section{Summary and Prospects} \label{sec:conclusion}
AT~2022dsb represents the only reported TDE in which the X-ray emission precedes optical emission. Its dramatic late-time X-ray emission is most likely to be produced by a repeated partial TDE. If that is the case, the orbital period of the donating star should be around 600 days, and we have witnessed three flares in this rpTDE. Nevertheless, repeated occultation of a warped outer disk or state transition caused by thermal-viscosity instability in the accretion disk cannot be fully excluded. Multiwavelength monitoring observations in the next few years should continue to capture spectacular phenomena which can finally unveil the exact driving factor of this event.

The ongoing wide-field X-ray survey of the EP wide-field X-ray telescope (WXT) is unraveling X-ray transients in real time. We expect it can capture new TDEs that are particularly bright in X-ray, including those similar to AT~2022dsb, in which the X-ray emission precedes optical emission. The FXT can precisely depict the X-ray flux and spectral evolution of TDEs. More such events can deepen our understanding of the TDE family and examine the correctness of the current TDE models.

\begin{acknowledgments}
This work is supported by the National Natural Science Foundation of China (grants 12522303,12603033) and the Strategic Priority Research Program of the Chinese Academy of Sciences (XDB0550200).
We thank the Swift Science Operations team for accepting our ToO requests and arranging the observations and commemorate the amazing Swift mission. We thank Zhu Liu and Peter Maksym for submitting XMM-Newton observation requests. We thank Cong Zhou, Jun Yang, Joheen Chakraborty and Rongfeng Shen for the very useful discussion. Z.Y.L. is supported by the DIM ORIGINES funded by the Region Île-de-France (grant IDF-DIM-ORIGINES-2024-2-01).
The ZTF forced-photometry service was funded under the Heising-Simons Foundation grant \#12540303 (PI: Graham). 
This
work is based on the data obtained with Einstein Probe, a space mission supported by Strategic Priority Program on Space Science of Chinese Academy of Sciences, in collaboration with ESA, MPE and CNES (Grant No. XDA15310000). 

\end{acknowledgments}

\bibliography{sample701}{}
\bibliographystyle{aasjournalv7}



\appendix

\section{Observation \& Data Reduction} \label{sec:reduce}

\subsection{ZTF \& ATLAS Optical Photometry} \label{sec:ztfatlas}
The ZTF differential point-spread-function (PSF) photometry is obtained through the ZTF Forced-Photometry Service \citep{Masci2019}. We perform the filtering and the baseline correction, then build the $g$- and $r$- band light curves. We also obtain the ATLAS differential photometry from the ATLAS forced photometry server \citep{Shingles2021}, and build the 1-day binned $c$- and $o$- band light curves. The Galactic extinction corrected light curves are shown in the top panel of Figure \ref{fig:lc}.

\subsection{Magellan Optical Spectroscopy}
We took one epoch of spectroscopy of AT2022dsb with the Magellan-Echelette (MagE) Spectrograph on the Magellan Baade telescope on June 4th, 2025. We used the 1.00"-wide slit with the standard MagE grating of 175 lines mm$^{-1}$. The data was reduced via standard pypeit routines, which include bias subtraction, flatfielding, and extraction. Flux calibration was performed using the spectra of EG274, a standard star observed during the same night with the same instrumental setup.

\subsection{Swift} \label{sec:swift}
Until October 4, 2025, 64 observations have been successfully performed by Swift XRT and UVOT under a series of target-of-opportunity (ToO) requests (ToO ID: 18327, PI: Malyali; ToO ID: 22527/22764/23091/23248, PI: Lin; ToO ID: 23263, PI: Pasham) and one guest investigator (GI) proposal (Prop. ID: 2124054, PI: Chakraborty). We retrieve the Swift data from HEASARC\footnote{\url{https://heasarc.gsfc.nasa.gov/cgi-bin/W3Browse/swift.pl}}, and process all data with \texttt{heasoft} v6.37. The reduction procedures are described below.

\subsubsection{UVOT} \label{sec:uvot}
For each UVOT image file, we exclude the extensions with bad photometric flags, and use \texttt{uvotimsum} to sum image files with multiple valid extensions. Then, we define the source and background regions as a circle of the radius of $5^{\prime\prime}$ and $20^{\prime\prime}$, respectively. After that, the task \texttt{uvotsource} performs photometry on each image. 
In Section~\ref{subsec:hostuv}, we carefully estimate the minimum host-galaxy UV contribution.

\subsubsection{XRT} \label{sec:xrt}
For each XRT epoch, we reduce the data by \texttt{xrtpipeline} and obtain the level 2 products. Then we use \texttt{xrtproducts} to extract the level 3 products. The source region is selected as a circle of the radius of $50^{\prime\prime}$, while the background region is defined as a source-free annulus with an inner radius of $120^{\prime\prime}$ and an outer radius of $240^{\prime\prime}$. We obtain the source and background photon counts in 0.3-10.0 keV by \texttt{ximage}. For images with photon counts in source region $N\leqslant15$, a Bayesian approach is applied to calculate the 3$\sigma$ lower and upper limits \citep{Kraft1991}; While for $N>15$, a Gaussian approach is adopted \citep{Evans2007,Evans2009}. The X-ray light curve is displayed in all panels of Figure \ref{fig:lc} and \ref{fig:lc+}.

\subsection{XMM-Newton X-ray Observations} \label{sec:xmm}
Several XMM-Newton observations of AT 2022dsb were performed under two ToO proposals (PIs: Z. Liu; P. Maksym). To reduce and analyze the XMM-Newton data, we use \texttt{heasoft} v6.34, the XMM-Newton Science Analysis Software (\texttt{SAS}) v21.0.0, and the latest calibration data files. Calibrated event files are generated from the observation data files (ODF) using \texttt{emproc} and \texttt{epproc} for the MOS and PN cameras, respectively, and periods of high particle background during each observation are filtered out following the official recommendation. Source spectra were extracted from a circle of radius 30$^{\prime\prime}$, centered on the Gaia EDR3 \citep{Gaia2021} position of ESO 583-G004, and background spectra were extracted from a source-free circle region with radius of 30$^{\prime\prime}$ on the same CCD. Only events with \texttt{PATTERN} <= 4 and \texttt{FLAG} == 0 were extracted for PN, while \texttt{PATTERN} <= 12 was applied for MOS1 and MOS2.

\subsection{eROSITA X-ray Observations} \label{sec:erass}
Currently, there is no open access to single-epoch data of eROSITA. 
We refer to \citet{Malyali2024} and adopt the upper limit of observed 0.2--2.0 keV flux $5\times10^{-14}$~erg~s$^{-1}$~cm$^{-2}$ for four non-detections (eRASS1--4) and observed and unabsorbed 0.2--2.0 keV flux log $F_{\rm 0.2-2.0\,keV,obs}=-12.46^{+0.07}_{-0.08}$ and log $F_{\rm 0.2-2.0\,keV,unobs}=-10.79^{+0.10}_{-0.14}$, respectively, for the eRASS5 detection. The ratio between the observed and unabsorbed eRASS5 flux is used to convert the upper limit of eRASS1-4 to unabsorbed flux.

\subsection{Einstein Probe (EP) X-ray Observations} \label{subsec:ep}
AT 2022dsb was initially accepted as a ToO target under proposal (PI: N. Jiang). Observations were conducted by the Follow-up X-ray Telescope (FXT) from June 10 to July 18, 2025. Later, it was selected as a follow-up target under a main science program (PI: D. Li). One FXT observation was performed on April 15, 2026. In addition, two back-to-back FXT observations were performed on August 14-15, 2026 under an EP Cycle 3 proposal (PI: Z. Lin). \texttt{fxtsoft} v1.30 is employed to reduce all FXT data. 
The source region is selected as a circle of the radius of $120^{\prime\prime}$ centered at the Gaia DR3 position, while the background region is defined as an annulus with an inner radius of $240^{\prime\prime}$ and an outer radius of $360^{\prime\prime}$ centered at the same position. The calculation of the count rate and the extraction of the spectrum are similar to the procedure of XRT. Since there is no significant difference between the derived luminosity between FXT-A and FXT-B, we choose FXT-B which collects more photons to represent the results. The FXT-B light curve is displayed in the all panels of Figure \ref{fig:lc} and \ref{fig:lc+}.

\subsection{X-ray Spectral Modeling}\label{subsec:xrayspec}
We perform X-ray spectral modeling of XMM-Newton/EPIC-pn, XRT and FXT-B observations using {\tt XSPEC} to properly convert the count rate to unabsorbed flux or luminosity, and enable comparison of flux and spectral shape on different stages taken by different X-ray instruments. 
Spectra grouped to a minimum of one count per bin are fitted over 0.2--10.0~keV for EPIC-pn and 0.3--10.0~keV for XRT and FXT-B by minimizing the C-statistic.
In particular, XRT observations are combined in rough 1-day bins to improve the signal-to-noise ratio. We consider redshifted power-law ({\tt powerlaw}) and single-temperature blackbody ({\tt bbodyrad}) models, together with their combination ({\tt powerlaw+bbodyrad}). All models included Galactic absorption through \texttt{TBabs}, with the hydrogen column density fixed at $N_{\rm H}=1.73\times10^{21}\,\mathrm{cm^{-2}}$ (obtained from the $N_{\rm H,tot}$ tool\footnote{\url{https://www.swift.ac.uk/analysis/nhtot/index.php}}, which utilizes the method of \citealt{Willingale2013} and in accordance with that used in \citealt{Malyali2024}), and the source redshift was fixed at $z=0.0234$ using \texttt{zashift}. We preferentially retained the single-component model with the lower C-statistic whenever it satisfies the heuristic criterion $Cstat/\mathrm{d.o.f.}\leq1$. Otherwise, the combined model was adopted for an improvement exceeding a nominal $3\sigma$ threshold under a $\chi^2$ approximation to $\Delta C$.
Parameter uncertainties are estimated using the Goodman-Weare ensemble Markov chain Monte Carlo sampler with 20 walkers, 5000 steps for each walker, and we report posterior medians with central 1-$\sigma$ credible intervals. 
Galactic-absorption-corrected (unabsorbed) fluxes and luminosities are evaluated from the selected models in the observer-frame 0.2--2.0~keV band. The fitted parameters are listed in Table~\ref{tab:xspecfit} and unabsorbed fluxes and luminosities are listed in Table~\ref{tab:xray_flux_luminosity}.

\begin{deluxetable*}{ccccccccccc}
\tablenum{A1}
\caption{Fitted parameters of eROSITA, XMM-Newton/EPIC-pn, EP/FXT-B \& Swift/XRT spectra (\texttt{tbabs*zashift*Model)}}\label{tab:xspecfit}
\tablewidth{0pt}
\tabletypesize{\footnotesize}
\setlength{\tabcolsep}{3pt}
\renewcommand{\arraystretch}{1.08}

\tablehead{
\colhead{MJD$_{\rm start}$} &
\colhead{MJD$_{\rm end}$} &
\colhead{Instrument} &
\multicolumn{2}{c}{\texttt{powerlaw} (PL)} &
\multicolumn{2}{c}{\texttt{bbodyrad} (BB)} &
\multicolumn{3}{c}{\texttt{powerlaw+bbodyrad} (both)} &
\colhead{Selected} \\
\cline{4-5}\cline{6-7}\cline{8-10}
& & &
\colhead{$\Gamma$} &
\colhead{Cstat/dof} &
\colhead{$kT_{\rm BB}$ (eV)} &
\colhead{Cstat/dof} &
\colhead{$\Gamma$} &
\colhead{$kT_{\rm BB}$ (eV)} &
\colhead{Cstat/dof} & \colhead{}
}

\decimalcolnumbers
\startdata
59627.400 & 59628.400 & eROSITA & \nodata & \nodata & $47^{+5}_{-5}$ & \nodata & \nodata & \nodata & \nodata & BB \\ 
59646.088 & 59646.363 & XMM/EPIC-pn & $2.51^{+0.29}_{-0.27}$ & 91.47/97 & $225.97^{+37.32}_{-32.55}$ & 97.16/97 & \nodata & \nodata & \nodata & PL \\ 
59820.376 & 59820.664 & XMM/EPIC-pn & $3.04^{+0.57}_{-0.56}$ & 76.14/92 & $181.10^{+64.63}_{-36.32}$ & 77.26/92 & \nodata & \nodata & \nodata & PL \\ 
60159.767 & 60159.878 & XMM/EPIC-pn & $4.79^{+0.28}_{-0.27}$ & 52.68/64 & $92.80^{+8.87}_{-8.95}$ & 67.40/64 & \nodata & \nodata & \nodata & PL \\ 
60825.047 & 60826.293 & Swift/XRT & $7.51^{+0.85}_{-0.73}$ & 15.77/23 & $44.90^{+9.75}_{-7.61}$ & 13.47/23 & \nodata & \nodata & \nodata & BB \\ 
60829.779 & 60829.862 & Swift/XRT & $5.35^{+0.15}_{-0.15}$ & 105.79/86 & $101.06^{+3.12}_{-2.96}$ & 94.37/86 & $6.73^{+1.63}_{-1.01}$ & $110.96^{+6.92}_{-7.55}$ & 78.28/84 & both \\ 
60836.530 & 60836.556 & EP/FXT-B & $5.53^{+0.06}_{-0.06}$ & 600.56/181 & $101.30^{+1.09}_{-1.06}$ & 240.38/181 & $3.67^{+0.64}_{-0.69}$ & $98.64^{+1.27}_{-1.20}$ & 216.41/179 & both \\ 
60837.548 & 60837.607 & EP/FXT-B & $5.70^{+0.06}_{-0.06}$ & 597.57/180 & $96.37^{+1.03}_{-1.03}$ & 299.27/180 & $2.26^{+0.68}_{-0.67}$ & $93.57^{+1.10}_{-1.12}$ & 227.11/178 & both \\ 
60839.615 & 60839.674 & EP/FXT-B & $4.75^{+0.05}_{-0.05}$ & 537.08/227 & $125.13^{+1.26}_{-1.26}$ & 380.63/227 & $3.12^{+0.42}_{-0.48}$ & $115.41^{+1.57}_{-1.60}$ & 239.47/225 & both \\ 
60840.666 & 60840.730 & EP/FXT-B & $4.54^{+0.05}_{-0.05}$ & 418.72/251 & $133.06^{+1.40}_{-1.39}$ & 496.21/251 & $3.35^{+0.27}_{-0.29}$ & $116.61^{+1.96}_{-1.95}$ & 243.40/249 & both \\ 
60850.114 & 60850.190 & EP/FXT-B & $4.71^{+0.05}_{-0.05}$ & 333.90/218 & $126.74^{+1.61}_{-1.53}$ & 362.41/218 & $3.51^{+0.33}_{-0.36}$ & $111.15^{+2.15}_{-2.25}$ & 202.79/216 & both \\ 
60856.190 & 60856.267 & EP/FXT-B & $5.81^{+0.11}_{-0.11}$ & 244.70/134 & $93.57^{+1.95}_{-1.86}$ & 145.28/134 & \nodata & \nodata & \nodata & BB \\ 
60859.208 & 60859.594 & Swift/XRT & $3.41^{+0.14}_{-0.14}$ & 81.03/120 & $189.87^{+8.62}_{-8.07}$ & 115.56/120 & \nodata & \nodata & \nodata & PL \\ 
60861.309 & 60861.316 & EP/FXT-B & $5.84^{+0.25}_{-0.24}$ & 100.42/83 & $90.87^{+4.07}_{-3.82}$ & 75.10/83 & \nodata & \nodata & \nodata & BB \\ 
60864.108 & 60864.314 & EP/FXT-B & $5.69^{+0.15}_{-0.15}$ & 184.45/122 & $95.26^{+2.76}_{-2.66}$ & 141.08/122 & $2.05^{+1.49}_{-1.07}$ & $92.60^{+2.97}_{-3.01}$ & 128.90/120 & both \\ 
60867.306 & 60867.326 & EP/FXT-B & $4.53^{+0.05}_{-0.05}$ & 457.71/228 & $133.27^{+1.47}_{-1.47}$ & 377.98/228 & $3.34^{+0.31}_{-0.34}$ & $121.37^{+2.00}_{-2.03}$ & 244.68/226 & both \\ 
60869.506 & 60869.645 & Swift/XRT & $5.17^{+0.12}_{-0.12}$ & 106.80/99 & $105.39^{+2.64}_{-2.57}$ & 89.19/99 & \nodata & \nodata & \nodata & BB \\ 
60870.371 & 60870.377 & EP/FXT-B & $5.77^{+0.24}_{-0.23}$ & 104.22/82 & $95.30^{+3.97}_{-3.90}$ & 74.51/82 & \nodata & \nodata & \nodata & BB \\ 
60872.304 & 60872.319 & EP/FXT-B & $5.50^{+0.09}_{-0.09}$ & 341.13/142 & $101.57^{+1.66}_{-1.68}$ & 131.35/142 & \nodata & \nodata & \nodata & BB \\ 
60879.501 & 60879.965 & Swift/XRT & $5.12^{+0.16}_{-0.16}$ & 93.81/89 & $103.43^{+3.44}_{-3.33}$ & 73.13/89 & \nodata & \nodata & \nodata & BB \\ 
60892.222 & 60892.817 & Swift/XRT & $4.49^{+0.66}_{-0.67}$ & 15.38/14 & $84.86^{+25.69}_{-30.91}$ & 19.46/14 & \nodata & \nodata & \nodata & PL \\ 
60904.274 & 60904.552 & Swift/XRT & $6.00^{+0.58}_{-0.55}$ & 18.34/26 & $76.22^{+9.50}_{-8.81}$ & 17.33/26 & \nodata & \nodata & \nodata & BB \\ 
60911.340 & 60911.424 & Swift/XRT & $6.27^{+0.29}_{-0.28}$ & 43.25/51 & $77.99^{+4.25}_{-4.03}$ & 35.77/51 & \nodata & \nodata & \nodata & BB \\ 
60920.093 & 60920.889 & Swift/XRT & $4.82^{+0.11}_{-0.11}$ & 143.32/107 & $114.35^{+2.96}_{-2.90}$ & 117.20/107 & $3.06^{+0.84}_{-1.04}$ & $107.53^{+3.39}_{-3.34}$ & 89.52/105 & both \\ 
60926.051 & 60926.576 & Swift/XRT & $5.74^{+0.15}_{-0.15}$ & 147.73/77 & $90.41^{+2.51}_{-2.47}$ & 93.48/77 & \nodata & \nodata & \nodata & BB \\ 
60931.180 & 60931.499 & Swift/XRT & $4.93^{+0.30}_{-0.29}$ & 53.41/54 & $102.52^{+5.98}_{-5.61}$ & 43.09/54 & \nodata & \nodata & \nodata & BB \\ 
60932.158 & 60933.183 & Swift/XRT & $5.35^{+0.10}_{-0.10}$ & 139.13/107 & $99.91^{+2.25}_{-2.09}$ & 127.20/107 & $4.75^{+0.55}_{-0.84}$ & $95.13^{+4.57}_{-3.37}$ & 100.95/105 & both \\ 
60933.443 & 60934.282 & Swift/XRT & $5.60^{+0.31}_{-0.31}$ & 44.48/55 & $84.80^{+4.37}_{-4.22}$ & 43.87/55 & \nodata & \nodata & \nodata & BB \\ 
60934.993 & 60936.174 & Swift/XRT & $5.31^{+0.14}_{-0.14}$ & 136.40/83 & $101.71^{+2.82}_{-2.83}$ & 76.97/83 & \nodata & \nodata & \nodata & BB \\ 
60937.452 & 60937.455 & Swift/XRT & $4.09^{+0.32}_{-0.33}$ & 55.19/42 & $127.19^{+9.73}_{-9.19}$ & 54.55/42 & \nodata & \nodata & \nodata & BB \\ 
60939.006 & 60940.060 & Swift/XRT & $4.86^{+0.11}_{-0.10}$ & 135.45/115 & $114.67^{+2.83}_{-2.76}$ & 136.54/115 & $4.20^{+0.50}_{-0.73}$ & $105.71^{+5.45}_{-4.57}$ & 103.14/113 & both \\ 
60941.984 & 60942.647 & Swift/XRT & $5.09^{+0.21}_{-0.21}$ & 56.40/74 & $105.22^{+4.40}_{-4.32}$ & 59.20/74 & \nodata & \nodata & \nodata & PL \\ 
60946.841 & 60948.391 & Swift/XRT & $4.90^{+0.07}_{-0.07}$ & 187.80/136 & $113.98^{+2.05}_{-1.97}$ & 195.15/136 & $4.84^{+0.24}_{-0.25}$ & $112.69^{+6.62}_{-5.49}$ & 134.69/134 & both \\ 
60951.821 & 60952.283 & Swift/XRT & $5.00^{+0.13}_{-0.12}$ & 136.48/98 & $109.66^{+2.96}_{-2.85}$ & 103.77/98 & \nodata & \nodata & \nodata & BB \\ 
\enddata

\tablecomments{
Columns (1)--(3) give the observation MJD interval and instrument.
Columns (4)--(5) and (6)--(7) give the single-component power-law and blackbody results, respectively.
Columns (8)--(10) give the combined-model results only when that model is selected.
Column (11) identifies the selected model: PL, BB, or both.
Parameters are posterior medians with the 15.865th--84.135th percentile intervals, except for the supplied eRASS5 value taken from \citet{Malyali2024}.
Cstat/dof gives the best-fit C-statistic and degrees of freedom.
XMM/EPIC-pn fits cover 0.2--10.0 keV; Swift/XRT and EP/FXT-B fits cover 0.3--10.0 keV.
}
\end{deluxetable*}

\clearpage

\startlongtable
\begin{deluxetable*}{cccccc}
\tablenum{A2}
\tablecaption{Unabsorbed 0.2--2.0 keV X-ray fluxes and luminosities\label{tab:xray_flux_luminosity}}
\tablewidth{0pt}
\tabletypesize{\footnotesize}
\setlength{\tabcolsep}{5pt}
\renewcommand{\arraystretch}{1.08}
\tablehead{
\colhead{MJD$_{\rm start}$} &
\colhead{MJD$_{\rm end}$} &
\colhead{Instrument} &
\colhead{ObsID} &
\colhead{$\log_{10}F_{\mathrm{0.2-2\,keV,unabs}}$} &
\colhead{$\log_{10}L_{\mathrm{0.2-2\,keV,unabs}}$} \\
& & & &
\colhead{$(\mathrm{erg\,cm^{-2}\,s^{-1}})$} &
\colhead{$(\mathrm{erg\,s^{-1}})$}
}
\decimalcolnumbers
\startdata
58906.000 & 59446.000 & eROSITA$^{\dagger}$ & eRASS1-4 & $<-11.63$ & $<42.46$ \\
59627.439 & 59628.439 & eROSITA$^{\dagger}$ & eRASS5 & $-10.79_{-0.14}^{+0.10}$ & $43.31_{-0.14}^{+0.10}$ \\
59643.005 & 59643.227 & Swift/XRT & 00015054002 & $<-11.24$ & $<42.86$ \\
59646.088 & 59646.363 & XMM/EPIC-pn & 0884960701 & $-13.43_{-0.11}^{+0.11}$ & $40.67_{-0.11}^{+0.11}$ \\
59649.703 & 59649.843 & Swift/XRT & 00015054003 & $<-11.24$ & $<42.85$ \\
59656.151 & 59656.163 & Swift/XRT & 00015054005 & $<-11.06$ & $<43.03$ \\
59663.969 & 59663.970 & Swift/XRT & 00015054006 & $<-10.43$ & $<43.66$ \\
59668.031 & 59668.226 & Swift/XRT & 00015054007 & $<-11.18$ & $<42.91$ \\
59673.806 & 59673.812 & Swift/XRT & 00015054008 & $<-10.77$ & $<43.33$ \\
59677.179 & 59677.454 & Swift/XRT & 00015054009 & $<-10.95$ & $<43.15$ \\
59683.206 & 59683.215 & Swift/XRT & 00015054010 & $<-11.25$ & $<42.85$ \\
59696.207 & 59696.756 & Swift/XRT & 00015054011 & $<-10.87$ & $<43.23$ \\
59701.252 & 59701.599 & Swift/XRT & 00015054012 & $<-11.17$ & $<42.93$ \\
59704.514 & 59704.987 & Swift/XRT & 00015054013 & $<-11.10$ & $<43.00$ \\
59729.052 & 59730.903 & Swift/XRT & 00015054014 & $<-10.83$ & $<43.26$ \\
59735.802 & 59735.817 & Swift/XRT & 00015054015 & $<-10.99$ & $<43.10$ \\
59803.947 & 59804.106 & XMM/EPIC-pn & 0892200101 & $<-13.32$ & $<40.78$ \\
59820.376 & 59820.664 & XMM/EPIC-pn & 0884962901 & $-13.42_{-0.24}^{+0.20}$ & $40.67_{-0.24}^{+0.20}$ \\
59855.147 & 59855.889 & Swift/XRT & 00015054016 & $<-11.38$ & $<42.71$ \\
59975.802 & 59975.939 & XMM/EPIC-pn & 0892200701 & $<-13.09$ & $<41.01$ \\
59992.498 & 59992.572 & Swift/XRT & 00015054017 & $<-10.91$ & $<43.19$ \\
60020.356 & 60020.706 & Swift/XRT & 00015054018 & $<-11.15$ & $<42.94$ \\
60026.190 & 60026.259 & Swift/XRT & 00015054019 & $<-11.22$ & $<42.88$ \\
60159.767 & 60159.878 & XMM/EPIC-pn & 0892200801 & $-11.81_{-0.09}^{+0.10}$ & $42.29_{-0.09}^{+0.10}$ \\
60485.548 & 60485.553 & Swift/XRT & 00097629001 & $<-10.75$ & $<43.34$ \\
60575.591 & 60576.518 & Swift/XRT & 00097629002 & $<-11.19$ & $<42.90$ \\
60825.047 & 60826.293 & Swift/XRT & 00015054020 & $-10.60_{-0.28}^{+0.28}$ & $43.50_{-0.28}^{+0.28}$ \\
60829.779 & 60829.862 & Swift/XRT & 00015054021 & $-9.89_{-0.29}^{+0.32}$ & $44.21_{-0.29}^{+0.32}$ \\
60836.530 & 60836.556 & EP/FXT-B & 11900266496 & $-10.07_{-0.02}^{+0.03}$ & $44.03_{-0.02}^{+0.03}$ \\
60837.548 & 60837.607 & EP/FXT-B & 11900267008 & $-10.03_{-0.02}^{+0.01}$ & $44.06_{-0.02}^{+0.01}$ \\
60839.615 & 60839.674 & EP/FXT-B & 11900269056 & $-10.17_{-0.02}^{+0.03}$ & $43.93_{-0.02}^{+0.03}$ \\
60840.666 & 60840.730 & EP/FXT-B & 11900270592 & $-10.16_{-0.03}^{+0.04}$ & $43.93_{-0.03}^{+0.04}$ \\
60850.114 & 60850.190 & EP/FXT-B & 11900282624 & $-10.10_{-0.04}^{+0.06}$ & $43.99_{-0.04}^{+0.06}$ \\
60856.190 & 60856.267 & EP/FXT-B & 11900290560 & $-10.45_{-0.03}^{+0.03}$ & $43.65_{-0.03}^{+0.03}$ \\
60859.208 & 60859.594 & Swift/XRT & 00015054023 & $-10.71_{-0.07}^{+0.07}$ & $43.38_{-0.07}^{+0.07}$ \\
60861.309 & 60861.316 & EP/FXT-B & 11900296192 & $-10.62_{-0.07}^{+0.06}$ & $43.48_{-0.07}^{+0.06}$ \\
60864.108 & 60864.314 & EP/FXT-B & 11900301184 & $-10.71_{-0.04}^{+0.05}$ & $43.39_{-0.04}^{+0.05}$ \\
60867.306 & 60867.326 & EP/FXT-B & 11900304896 & $-10.14_{-0.03}^{+0.05}$ & $43.96_{-0.03}^{+0.05}$ \\
60869.506 & 60869.645 & Swift/XRT & 00015054024 & $-10.50_{-0.03}^{+0.03}$ & $43.60_{-0.03}^{+0.03}$ \\
60870.371 & 60870.377 & EP/FXT-B & 11900308992 & $-10.55_{-0.06}^{+0.06}$ & $43.54_{-0.06}^{+0.06}$ \\
60872.304 & 60872.319 & EP/FXT-B & 11900311680 & $-10.26_{-0.02}^{+0.02}$ & $43.83_{-0.02}^{+0.02}$ \\
60879.501 & 60879.965 & Swift/XRT & 00015054025 & $-10.69_{-0.04}^{+0.04}$ & $43.40_{-0.04}^{+0.04}$ \\
60892.222 & 60892.817 & Swift/XRT & 00015054026 & $-11.14_{-0.26}^{+0.28}$ & $42.96_{-0.26}^{+0.28}$ \\
60904.274 & 60904.552 & Swift/XRT & 00015054027 & $-11.35_{-0.15}^{+0.16}$ & $42.74_{-0.15}^{+0.16}$ \\
60911.340 & 60911.424 & Swift/XRT & 00015054028 & $-10.73_{-0.07}^{+0.06}$ & $43.37_{-0.07}^{+0.06}$ \\
60920.093 & 60920.889 & Swift/XRT & 00015054029 & $-10.43_{-0.04}^{+0.06}$ & $43.66_{-0.04}^{+0.06}$ \\
60926.051 & 60926.576 & Swift/XRT & 00015054030 & $-10.38_{-0.04}^{+0.04}$ & $43.72_{-0.04}^{+0.04}$ \\
60931.181 & 60931.185 & Swift/XRT & 00015054031 & $-10.74_{-0.08}^{+0.08}$ & $43.36_{-0.08}^{+0.08}$ \\
60931.497 & 60931.499 & Swift/XRT & 00015054032 & $-10.30_{-0.06}^{+0.06}$ & $43.80_{-0.06}^{+0.06}$ \\
60932.159 & 60932.163 & Swift/XRT & 00015054034 & $-10.31_{-0.07}^{+0.07}$ & $43.78_{-0.07}^{+0.07}$ \\
60932.282 & 60932.482 & Swift/XRT & 00015054033 & $-10.09_{-0.02}^{+0.02}$ & $44.01_{-0.02}^{+0.02}$ \\
60932.402 & 60932.407 & Swift/XRT & 00015054035 & $-10.13_{-0.06}^{+0.05}$ & $43.97_{-0.06}^{+0.05}$ \\
60932.596 & 60932.599 & Swift/XRT & 00015054036 & $-9.95_{-0.06}^{+0.06}$ & $44.14_{-0.06}^{+0.06}$ \\
60932.866 & 60932.870 & Swift/XRT & 00015054037 & $-9.94_{-0.05}^{+0.04}$ & $44.15_{-0.05}^{+0.04}$ \\
60933.181 & 60933.184 & Swift/XRT & 00015054038 & $-9.82_{-0.05}^{+0.05}$ & $44.27_{-0.05}^{+0.05}$ \\
60933.444 & 60933.447 & Swift/XRT & 00015054039 & $-10.61_{-0.10}^{+0.09}$ & $43.49_{-0.10}^{+0.09}$ \\
60933.504 & 60933.506 & Swift/XRT & 00015054040 & $-10.62_{-0.11}^{+0.10}$ & $43.48_{-0.11}^{+0.10}$ \\
60933.827 & 60933.829 & Swift/XRT & 00015054041 & $-10.27_{-0.07}^{+0.07}$ & $43.83_{-0.07}^{+0.07}$ \\
60934.280 & 60934.283 & Swift/XRT & 00015054043 & $-10.28_{-0.07}^{+0.07}$ & $43.82_{-0.07}^{+0.07}$ \\
60934.994 & 60935.001 & Swift/XRT & 00015054044 & $-10.10_{-0.03}^{+0.03}$ & $43.99_{-0.03}^{+0.03}$ \\
60935.898 & 60935.901 & Swift/XRT & 00015054045 & $-10.41_{-0.07}^{+0.07}$ & $43.68_{-0.07}^{+0.07}$ \\
60936.170 & 60936.175 & Swift/XRT & 00015054046 & $-10.35_{-0.05}^{+0.04}$ & $43.75_{-0.05}^{+0.04}$ \\
60937.452 & 60937.455 & Swift/XRT & 00015054048 & $-10.57_{-0.08}^{+0.07}$ & $43.53_{-0.08}^{+0.07}$ \\
60939.007 & 60939.009 & Swift/XRT & 00015054050 & $-10.62_{-0.11}^{+0.10}$ & $43.48_{-0.11}^{+0.10}$ \\
60939.394 & 60939.660 & Swift/XRT & 00015054049 & $-10.03_{-0.02}^{+0.02}$ & $44.06_{-0.02}^{+0.02}$ \\
60940.057 & 60940.061 & Swift/XRT & 00015054051 & $-10.08_{-0.04}^{+0.04}$ & $44.02_{-0.04}^{+0.04}$ \\
60941.985 & 60941.988 & Swift/XRT & 00015054052 & $-9.43_{-0.05}^{+0.04}$ & $44.67_{-0.05}^{+0.04}$ \\
60942.643 & 60942.648 & Swift/XRT & 00015054053 & $-9.87_{-0.05}^{+0.05}$ & $44.23_{-0.05}^{+0.05}$ \\
60946.842 & 60946.846 & Swift/XRT & 00015054060 & $-9.97_{-0.05}^{+0.05}$ & $44.13_{-0.05}^{+0.05}$ \\
60946.912 & 60946.915 & Swift/XRT & 00015054066 & $-9.76_{-0.05}^{+0.05}$ & $44.33_{-0.05}^{+0.05}$ \\
60946.980 & 60946.984 & Swift/XRT & 00015054055 & $-9.88_{-0.05}^{+0.04}$ & $44.21_{-0.05}^{+0.04}$ \\
60947.107 & 60947.111 & Swift/XRT & 00015054056 & $-10.08_{-0.06}^{+0.05}$ & $44.01_{-0.06}^{+0.05}$ \\
60947.301 & 60947.306 & Swift/XRT & 00015054058 & $-9.83_{-0.04}^{+0.04}$ & $44.27_{-0.04}^{+0.04}$ \\
60947.421 & 60947.953 & Swift/XRT & 00015054054 & $-10.10_{-0.02}^{+0.02}$ & $43.99_{-0.02}^{+0.02}$ \\
60947.631 & 60947.638 & Swift/XRT & 00015054062 & $-10.14_{-0.05}^{+0.04}$ & $43.95_{-0.05}^{+0.04}$ \\
60947.679 & 60947.680 & Swift/XRT & 00015054063 & $-9.83_{-0.09}^{+0.08}$ & $44.26_{-0.09}^{+0.08}$ \\
60947.814 & 60947.815 & Swift/XRT & 00015054064 & $-10.08_{-0.11}^{+0.10}$ & $44.02_{-0.11}^{+0.10}$ \\
60948.197 & 60948.198 & Swift/XRT & 00015054069 & $-10.17_{-0.12}^{+0.11}$ & $43.92_{-0.12}^{+0.11}$ \\
60948.264 & 60948.266 & Swift/XRT & 00015054070 & $-9.70_{-0.05}^{+0.05}$ & $44.40_{-0.05}^{+0.05}$ \\
60948.326 & 60948.327 & Swift/XRT & 00015054072 & $-9.95_{-0.11}^{+0.10}$ & $44.15_{-0.11}^{+0.10}$ \\
60948.391 & 60948.392 & Swift/XRT & 00015054071 & $-10.11_{-0.15}^{+0.13}$ & $43.98_{-0.15}^{+0.13}$ \\
60951.821 & 60952.283 & Swift/XRT & 00015054075 & $-10.55_{-0.03}^{+0.03}$ & $43.55_{-0.03}^{+0.03}$ \\
61145.678 & 61145.757 & EP/FXT-B & 11900687744 & $<-12.53$ & $<41.57$ \\
61266.372 & 61266.389 & EP/FXT-B & 11900848512 & $<-12.24$ & $<41.86$ \\
61267.369 & 61267.387 & EP/FXT-B & 11900850176 & $<-12.17$ & $<41.92$ \\
\enddata
\tablecomments{
$^{\dagger}$ eROSITA data are taken from \citet{Malyali2024}.
}
\end{deluxetable*}

\begin{figure*}[htb!]
    \centering
    \epsscale{1.0}
    \figurenum{A1}
    \plotone{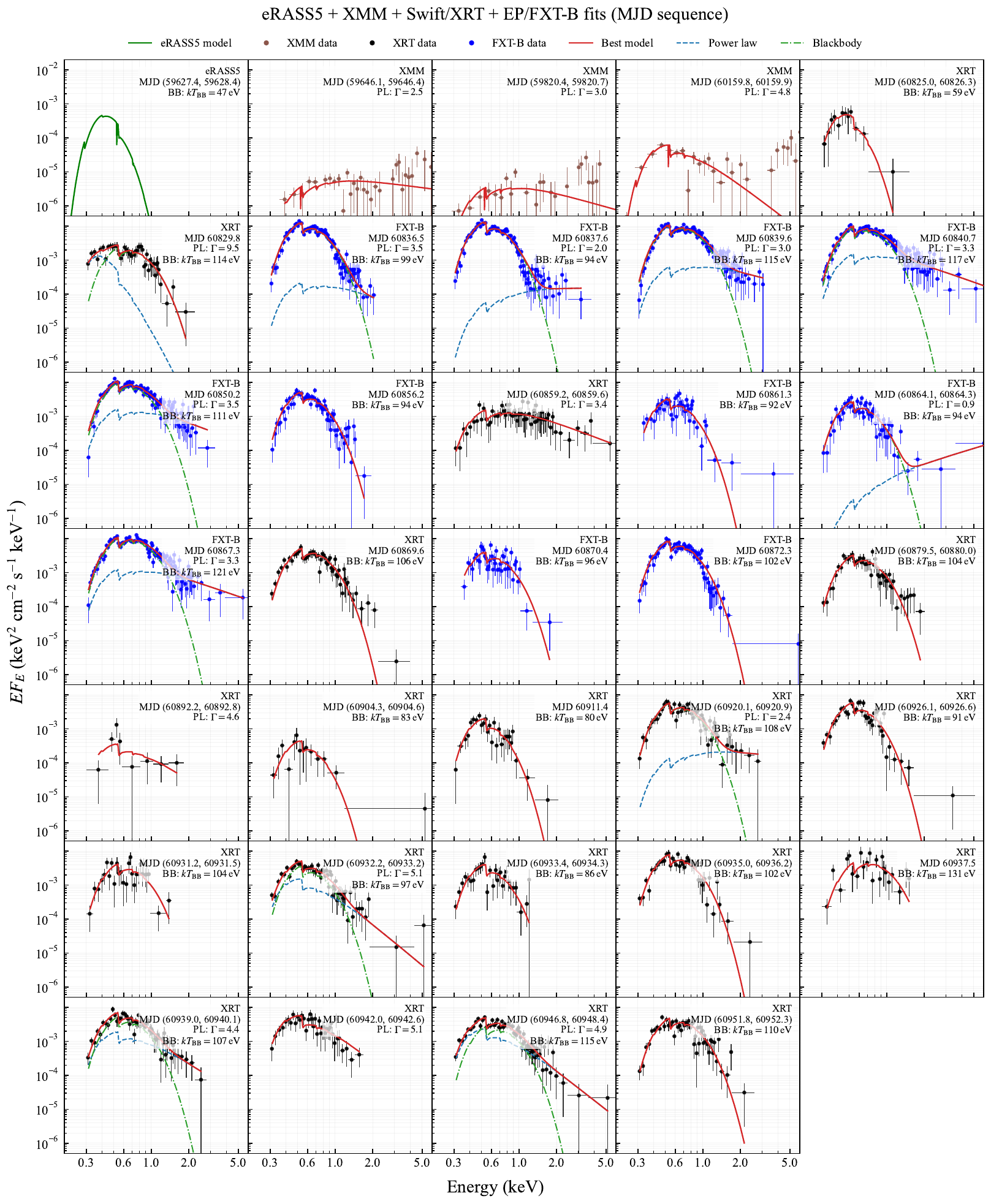}
    \caption{The best-fit models for all detected epochs of eROSITA, XMM-Newton/EPIC-pn, Swift/XRT, EP/FXT-B, arranged in MJD sequence. The detailed fitting results are listed in Table~\ref{tab:xspecfit}.}
    \label{fig:allspec}
\end{figure*}

\section{Host galaxy}

\subsection{Host-galaxy UV Contribution}\label{subsec:hostuv}

\subsubsection{Spectral Energy Distribution Fitting}\label{subsec:sedfit}
\begin{figure*}[htb!]
    \centering
    \centering
    \figurenum{B1}
    \subfigure[\texttt{CIGALE} best-fit model]{
        \includegraphics[width=8cm]{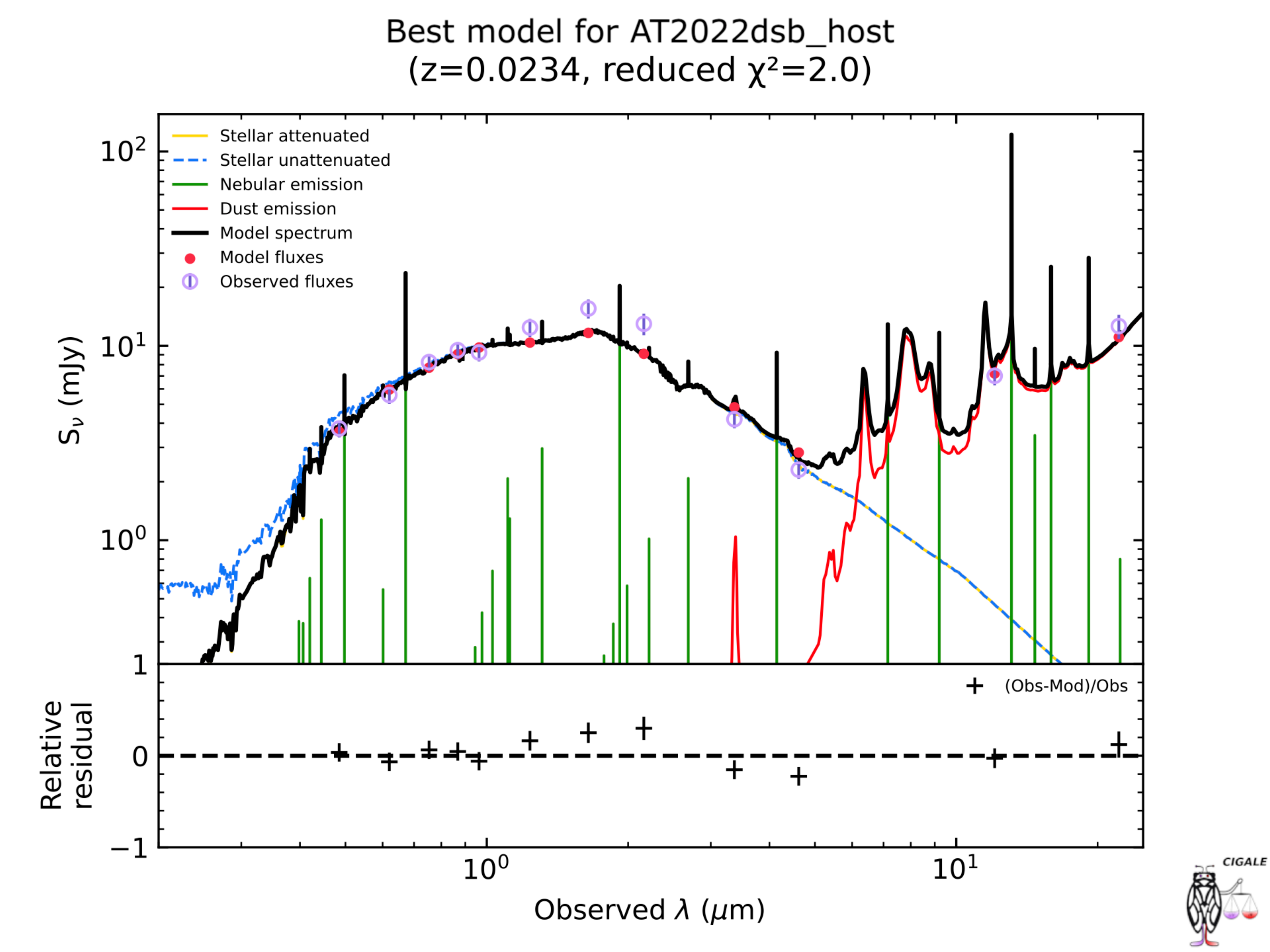}
    }
    \subfigure[Swift UVOT synthetic magnitudes]{
        \includegraphics[width=8cm]{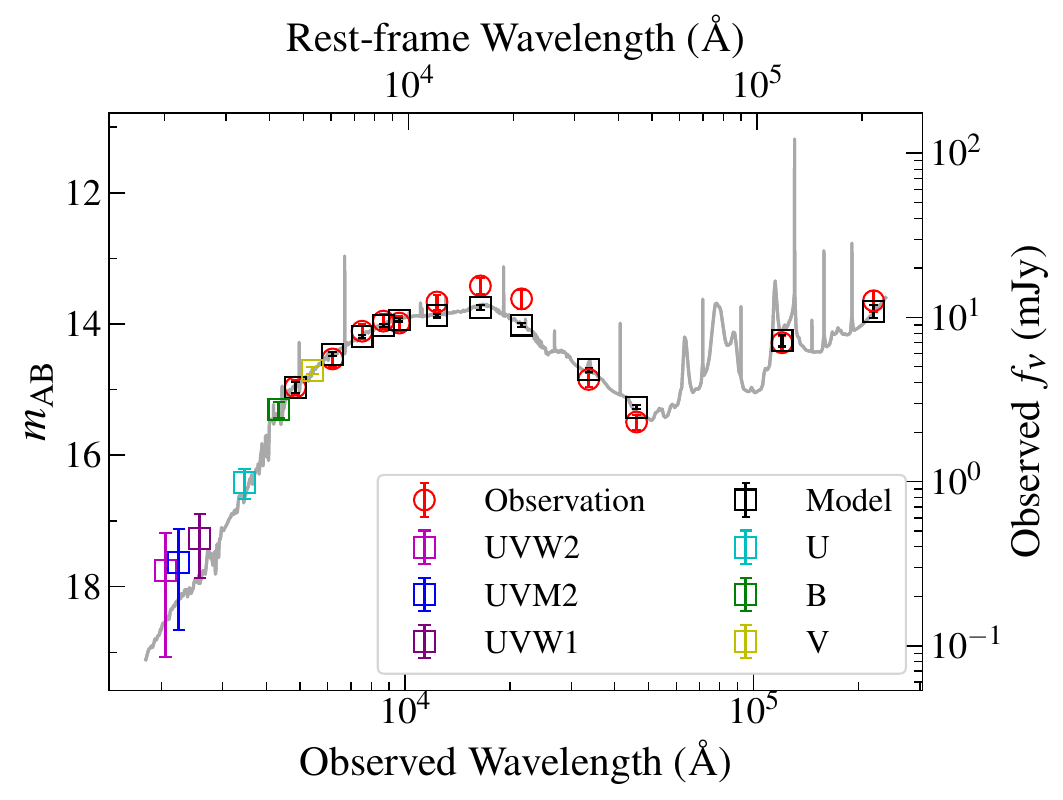}
    }
    \caption{\textbf{Left panel:} The best-fit \texttt{CIGALE} model on the host-galaxy SED yields a decent match with reduced $\chi^2=2.0$, the excess is mainly caused by the 2MASS photometry. \textbf{Right panel:} The synthetic magnitudes of six UVOT bands (UVW2, UVM2, UVW1, U, B, V). The UV magnitudes are unfortunately poorly constrained. An alternative estimation is introduced in Section \ref{subsec:plateau}.}
    \label{fig:sed}
\end{figure*}

Although SED fitting has already been performed in \citet{Malyali2024}, we need to do again in order to evaluate the UV contribution of the host galaxy and subtract them from the UVOT photometry. We build the SED using photometry from the Panoramic Survey Telescope and Rapid Response System \citep[Pan-STARRS;][]{Flewelling2020,Waters2020} DR2, the Two Micron All-Sky Survey \citep[2MASS;][]{Skrutskie2006}; the unWISE catalog \citep{Schlafly2019}, and AllWISE catalog \citep{Cutri2014}. Unfortunately, GALEX did not visit this region, therefore, no pre-outburst UV photometry is available. After correcting for the Galactic extinction, an SED fitting is performed on the Code Investigating GALaxy Emission \citep[\texttt{CIGALE}, v2025.1;][]{Boquien2019}. We adopt an exponential star formation history (SFH) with an optional exponential burst, a single stellar population of \citet{Bruzual2003}, a modified \citet{Calzetti2000} dust attenuation law, a dust emission component with contribution of AGN component that is parameterized by \citet{Dale2014}. Table~\ref{tab:galphoto} lists all the photometry used in the fitting.
Figure~\ref{fig:sed} displays the best-fit \texttt{CIGALE} model on the host-galaxy SED (left panel) and synthetic magnitudes of six UVOT bands (right panel). The best-fit AGN contribution is 0, which indicates that no AGN component is needed. The derived stellar mass is log~$(M_{\star}/M_\odot)=10.18\pm0.05$. Using the relation of \citet{Reines2015} we derive a black hole mass of log $(M_{\rm BH}/M_\odot)=6.60\pm0.28$. The SED fitting unfortunately cannot well constrain the UV brightness of the galaxy. Thus, in the next section, we introduce an alternative method to evaluate the host-galaxy contribution to the UVOT photometry, and determine whether the UV photometry supports the existence of a plateau between flaring periods.

\begin{deluxetable}{ccc}
\tablenum{B1}
\tablecaption{Host-galaxy photometry used in the SED fitting \label{tab:galphoto}}
\tablewidth{10pt}
\tabletypesize{\footnotesize}
\setlength{\tabcolsep}{6pt}
\renewcommand{\arraystretch}{1.0}
\tablehead{
\colhead{Instrument} &
\colhead{  Band  } &
\colhead{Corrected Flux (mJy)}}
\startdata
Pan-STARRS & $g$ & 3.76 $\pm$ 0.38\\
Pan-STARRS & $r$ & 5.59 $\pm$ 0.56\\
Pan-STARRS & $i$ & 8.24 $\pm$ 0.82\\
Pan-STARRS & $z$ & 9.49 $\pm$ 0.95\\
Pan-STARRS & $y$ & 9.24 $\pm$ 0.93\\
2MASS & $J$ & 12.42 $\pm$ 1.33\\
2MASS & $H$ & 15.56 $\pm$ 1.74\\
2MASS & $K_s$ & 12.98 $\pm$ 1.65\\
WISE & W1 & 4.19 $\pm$ 0.43\\
WISE & W2 & 2.31 $\pm$ 0.24\\
WISE & W3 & 7.01 $\pm$ 0.75\\
WISE & W4 & 12.63 $\pm$ 1.80
\enddata
\end{deluxetable}

\subsubsection{Estimation of a Possible Optical-UV Plateau}\label{subsec:plateau}
In \citet{Mummery2026}, the authors declared that a clear UV plateau existed from $\sim$200 to $\sim$1000 days since the discovery. We successfully restore the UV data points in Figure 23 of the article using the non-Galactic-extinction-corrected and non-host-subtracted Swift UVOT photometry. Unfortunately, the Galactic extinction for this source is $E(B-V)=0.213$~mag, which is significant for UV bands, and the proximity and brightness of the host galaxy indicate that the UV emission from the host galaxy could be non-negligible. Since no GALEX photometry is available, we extend the SED from ZTF-$g$ and $r$ bands to UV bands to evaluate the maximum transient UV contribution, and compare it with the UVOT photometry to determine whether a plateau existed between that period. 

\begin{figure*}[htb!]
    \centering
    \centering
    \figurenum{B2}
    \subfigure{
        \includegraphics[width=8cm]{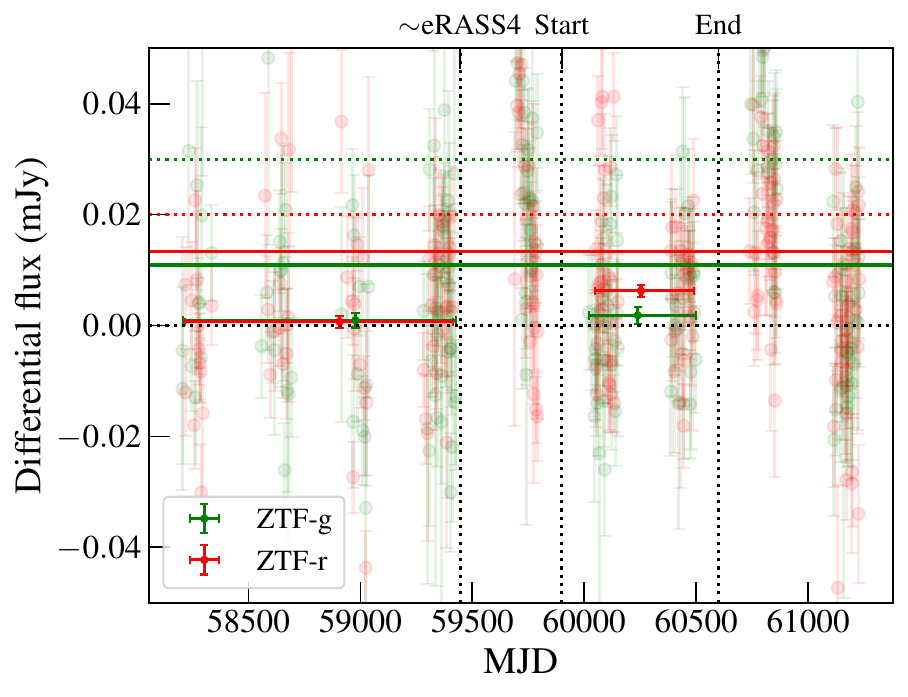}
    }
    \subfigure{
        \includegraphics[width=8cm]{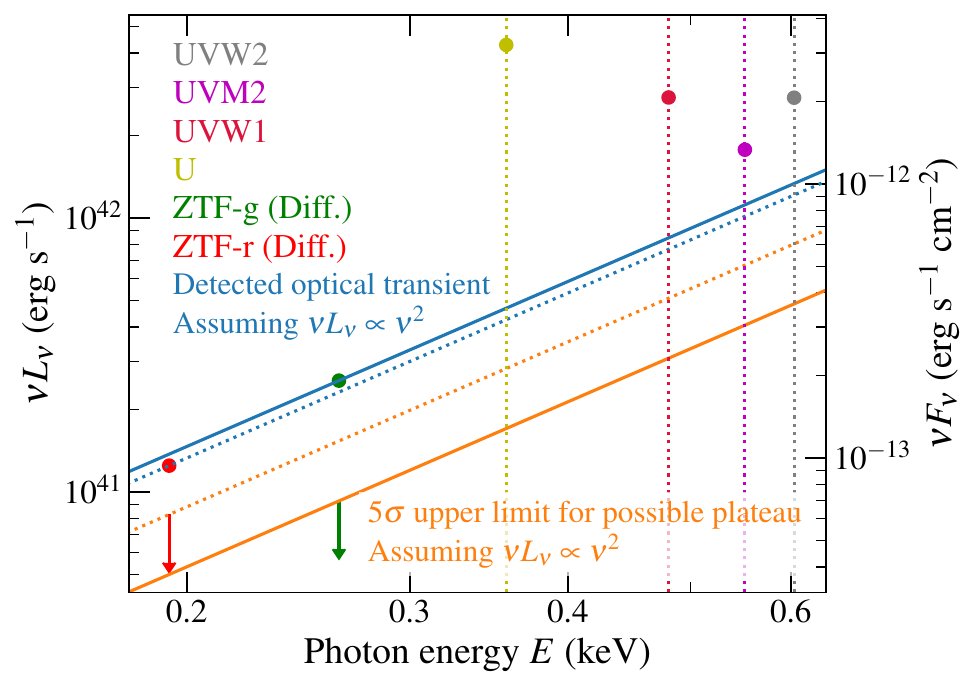}
    }
    \caption{\textbf{Left panel:} The ZTF binned light curves for the pre-outburst state (before MJD = 59446, approximately when eRASS4 was performed) and the possible plateau state (59800 $<$ MJD $<$ 60600). The brightening in both bands ($\Delta f_{\nu}$) does not exceed 5$\sigma_{\Delta f_{\nu}}$. We derive 5$\sigma$ upper limits as $f_{\nu,5\sigma}=\Delta f_{\nu}+5\sigma_{\Delta f_{\nu}}$. \textbf{Right panel:} The host-galaxy UV contribution, which is the difference between total UVOT-band (UVW2/UVM2/UVW1/U) fluxes and predicted upper limits by extending SED from ZTF-$g$ and $r$ band to UVOT bands assuming $\nu f_{\nu}\propto \nu^{2}$ or i.e., $f_{\lambda}\propto\lambda^{-3}$, is unambiguously non-negligible, and is very likely dominant in the UVOT photometry. The 5$\sigma$ upper limits of ZTF-$g$ and $r$ bands are plotted in green and red down arrows, respectively. The green and red dots mark the flux of the detected optical counterpart during the third X-ray flaring period, which is the maximum possible flux. The predicted UV flux in this extreme case is still not enough to account for all UVOT detected flux. We confirm that the discovery of optical-UV plateau in the previous work was likely a result from neglecting the host-galaxy UV contribution.}
    \label{fig:hostuv}
\end{figure*}

To estimate the possible plateau between two optical flares where differential fluxes of ZTF-$g$ and $r$ bands were above the baseline, we first define the pre-outburst state to be before MJD $=$ 59446 (approximate eRASS4), and the possible plateau state to be 59800 $<$ MJD $<$ 60600. Then we bin the Galactic-extinction-corrected ZTF $g$- and $r$-band light curves during this period and confirm that the brightening in both bands ($\Delta f_{\nu}$) does not exceed 5$\sigma_{\Delta f_{\nu}}$ (left panel of Fig.~\ref{fig:hostuv}). We derive 5$\sigma$ upper limits as $f_{\nu,5\sigma}=\Delta f_{\nu}+5\sigma_{\Delta f_{\nu}}$. Next, we perform {\tt uvotimsum} task to stack the UVOT images during the possible plateau state, and the {\tt uvotsource} task performs photometry on each stacked image. Galactic extinction correction is employed onto the resulting fluxes. Finally, we extend the SED from ZTF-$g$ and $r$ bands to UV bands using the relation $\nu f_{\nu}\propto \nu^{2}$ (or $f_{\lambda}\propto\lambda^{-3}$), which represents the steepest slope that allows the highest UV luminosity among the TDE models \citep[e.g.,][]{Mummery2026,Mockler2026,Thomsen2026} and in observed TDEs \citep[e.g.,][]{Lin2025,Zhu2025,Hammerstein2026}. We find that the predicted UV luminosity in all UV bands is significantly lower than the observed luminosity, even if we adopt the maximum possible flux, the ZTF $g$- and $r$-band flux of the observed second optical counterpart, $f_{\nu}$(ZTF-$g$)$\,\sim0.03$ mJy, $f_{\nu}$(ZTF-$r$)$\,\sim0.02$ mJy (right panel of Fig.~\ref{fig:hostuv}). The result shows that the host-galaxy UV contribution is unambiguously non-negligible, and is very likely dominant in the UVOT photometry. We confirm that the overlooked significant UV contribution from the host galaxy probably led to the false discovery of a clear optical-UV plateau in the previous work, and adopt the UV flux derived from $f_{\nu,5\sigma}$(ZTF-$r$) as the maximum transient contribution, so that the minimum host-galaxy UV contribution can be calculated (Fig. \ref{fig:lc}).

\subsection{pPXF fitting plot of the host galaxy spectrum}

\begin{figure*}[htb!]
    \centering
    \epsscale{1.0}
    \figurenum{B3}
    \plotone{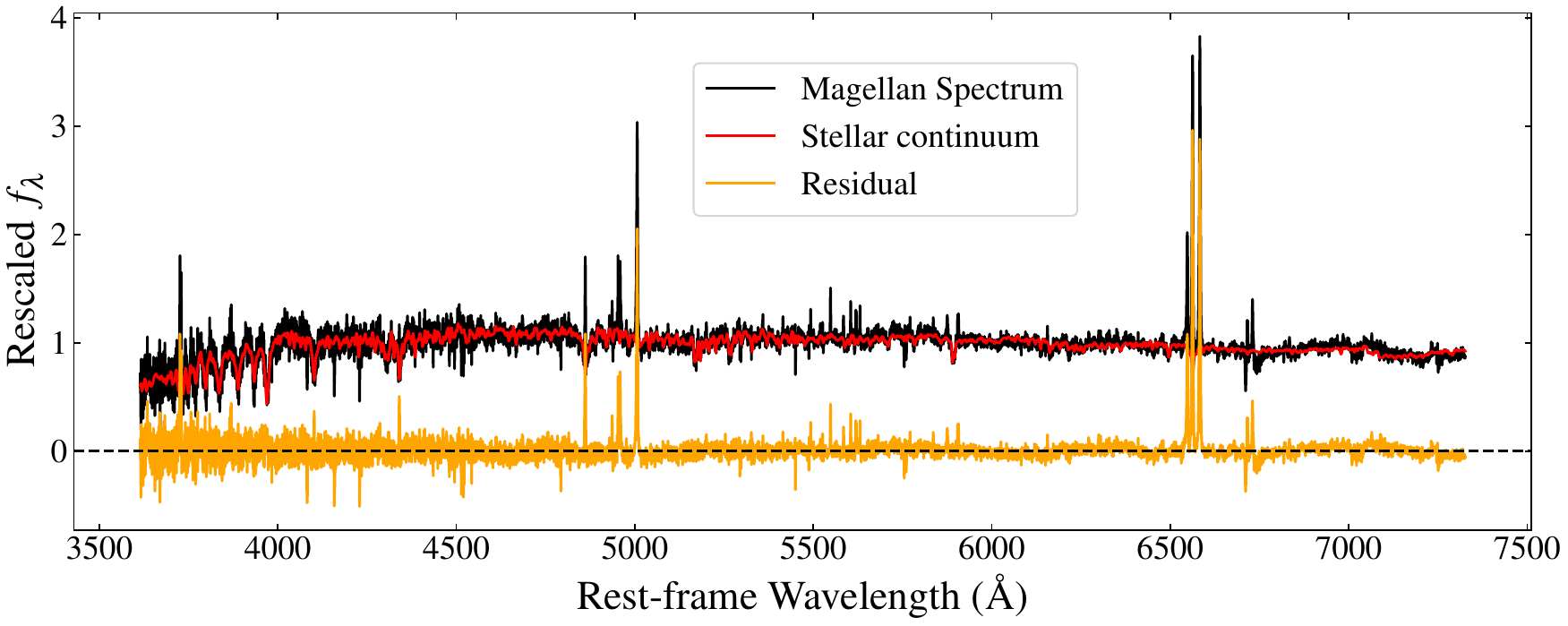}
    \caption{The \texttt{pPXF} fitting result of the Magellan/MagE spectrum. The velocity dispersion derived from the stellar continuum is 84.52 $\pm$ 3.80 km~s$^{-1}$.}
    \label{fig:ppxf}
\end{figure*}

Figure~\ref{fig:ppxf} shows the \texttt{pPXF} fitting result of the Magellan/MagE spectrum. The velocity dispersion derived from the stellar continuum is 84.52 $\pm$ 3.80 km~s$^{-1}$.


\end{document}